\documentclass[a4paper,11pt]{article}
\pdfoutput=1
\usepackage{jheppub}
\usepackage{lmodern}
\usepackage{tikz,pgfplots}
\pgfplotsset{compat=1.18}
\usetikzlibrary{positioning,arrows.meta,calc}
\usepackage{amssymb,amsfonts}

\newcommand{\F}{\mathfrak{F}}
\newcommand{\Eu}{\mathcal{D}}
\newcommand{\PB}{\Pi^B_Q}

\title{Perturbative/non-perturbative relations from $\beta$-ensembles}

\author[a,b]{Ilmar Gahramanov}

\affiliation[a]{Department of Physics, Bogazici University,\\ 34342 Bebek, Istanbul, T\"urkiye}
\affiliation[b]{Center for Mathematics and its Applications, Khazar University,\\
Mehseti St.~41, AZ1096, Baku, Azerbaijan}

\emailAdd{ilmar.gahramanov@bogazici.edu.tr}

\abstract{
We show that in Krefl's cubic $\beta$-ensemble a rescaling of all eigenvalues relates the derivative with
respect to the parameter of the potential to the derivative with respect to $\hbar$. The quantum B-period is
invariant under this rescaling, and its Gaussian normalization gives the inhomogeneous term of the P/NP
relation. As a result, Krefl's relation and the P/NP relation are equivalent in perturbation theory.
We identify Krefl's model with the quantum-corrected double well of Koz\c{c}az and give the change of
variables that maps it to the deformed anharmonic oscillator of \c{C}avu\c{s}o\u{g}lu, Koz\c{c}az and Tezgin. The corresponding relations are the
same relation in different coordinates, and the scaled residue of the spectral curve is fixed by the total
filling of the ensemble, up to the choice of branch. For the symmetric triple well, the quartic ensemble predicts the first two relative
corrections to the splitting of the lowest outer doublet, which we test against parity-resolved
eigenvalues.
}


\begin{document}
\maketitle
\flushbottom

\section{Introduction}

There is a wealth of research on the interplay between perturbative and non-perturbative physics in
quantum mechanics. The idea that the full energy spectrum, including multi-instanton effects, can be
obtained from an ``exact'' quantization condition goes back to the work of Zinn-Justin in the early
1980s \cite{ZJ83}. Later Zinn-Justin and Jentschura formulated such conditions for a large class of
potentials \cite{ZJJ1,ZJJ2,JSZJ}. In these conditions the spectrum is encoded in two functions, namely the
perturbative function $B$, related to the energy level, and the non-perturbative function $A$.

An early relation between the perturbative energy and the ionization rate was found by Hoe et al.\ for the Stark effect in hydrogenic ions \cite{Hoe}. For the cubic anharmonic oscillator, \'Alvarez and Casares showed how to reconstruct the exponentially small contributions to the energy from the perturbative expansion \cite{AC0,AC}. \'Alvarez, Howls and Silverstone studied the quartic oscillator \cite{AHS}, and \'Alvarez derived the multi-instanton expansion for the symmetric double well \cite{Alv}. Dunne and \"Unsal subsequently developed a uniform-WKB formulation and treated further potentials \cite{DU1,DU2}. In the conventions used here, the perturbative/non-perturbative (P/NP) relation reads
\begin{equation}\label{DUgen}
\frac{\partial E}{\partial B}=-\frac{g}{S}\left(B+g\frac{\partial A}{\partial g}\right),
\end{equation}
where $g$ stands for the coupling constant and $S$ for the instanton action. Thus the
non-perturbative function $A$ is determined by the perturbative energy, up to a $g$-independent term.

This curious phenomenon has been studied from several points of view. Ba\c{s}ar, Dunne and \"Unsal
explained it \cite{BD,BDU} in terms of the quantum geometry of the spectral curve, via the Wronskian of
quantum periods and a quantum version of Matone's relation. It was shown in \cite{GM} that it
coincides with a Whitham equation of motion in the $\Omega$-deformed gauge theory, and in \cite{CM} it was
related to the refined holomorphic anomaly equation. Parametric extensions for deformed genus-one
curves were found by \c{C}avu\c{s}o\u{g}lu, Koz\c{c}az and Tezgin
\cite{CKT1,CKT2}, and the relation was extended to quasi-exactly solvable systems \cite{KSTU}. See also
the work of Misumi and Pazarba\c{s}\i{} on different cycle sectors \cite{MP1,MP}.

The relation holds for genus-one potentials and fails in its simplest form for higher-genus
potentials \cite{GT}. Quantum periods beyond genus one were studied in \cite{FKN,KG}. T\"ure and \"Unsal
obtained a P/NP relation for anharmonic oscillators of arbitrary genus \cite{TU}, and Koz\c{c}az
derived P/NP relations from Whitham flows and the Riemann bilinear identity \cite{Koz}. In this approach the relation describes
the variation of $A$ along a flow in parameter space which preserves the quantum residue of the WKB
differential and keeps the perturbative period $B$ fixed. In \cite{G2} the
P/NP relation for anharmonic oscillators of higher genus is written as a Whitham-type flow, in which the
instanton action is replaced by an energy-dependent pairing of quantum periods. \c{C}avu\c{s}o\u{g}lu
and Tezgin derived P/NP relations at arbitrary genus from residue-free deformations of the WKB
differential \cite{CT}, and Kaya, Konya and Koz\c{c}az constructed families of P/NP flows for
higher-genus potentials, including the general and the quantum-corrected sextic potentials \cite{KKK}.

At about the same time as the work of Dunne and \"Unsal, Krefl arrived \cite{Krefl1} at a closely related
relation from a different direction. He studied the $\beta$-ensemble with cubic potential in a particular
large $N$ limit, in which the ensemble free energy gives the energy of a double-well potential with a
symmetry-breaking term, and the function $A$ arises from a quantum B-period. Krefl observed that
\begin{equation}\label{Kreflintro}
\frac1\hbar\frac{\partial E_p}{\partial N}=-4\frac{\partial A}{\partial\delta},
\end{equation}
where $\delta$ is a parameter of the potential. Unlike (\ref{DUgen}), it contains a derivative with
respect to a parameter of the potential instead of the coupling, and, like the flow relations of
\cite{Koz}, it has no separate $B$-term.

It is natural to expect that the two relations are connected by the scaling behaviour of the problem.
Such homogeneity of the WKB expansion was already noted in \cite{BDU}, and rescalings of the potential are
used in \cite{CKT1,CKT2,TU,G2}. In this paper, we make this connection precise at the
level of the $\beta$-ensemble. The key ingredient is the following identity for the non-perturbative
function of Krefl's model:
\begin{equation}\label{mainresult}
\hbar\frac{\partial A}{\partial\hbar}+\frac23\,\delta\frac{\partial A}{\partial\delta}=-B .
\end{equation}
In the ensemble it follows from an exact rescaling of the eigenvalues, and its inhomogeneous term is the
Gaussian normalization of the ensemble. The same argument applies to the quartic ensemble, whose spectral
curve has genus two, and there it leads to predictions for the spectrum which can be tested numerically.
Our results can be summarized as follows.
\begin{itemize}
\item The identity (\ref{mainresult}) holds to all orders in $\hbar$, and its inhomogeneous term comes from
the Mehta integral. With this identity Krefl's relation and the P/NP relation are equivalent. The energy
is the $\hbar$-derivative of the free energy, which in the large $N$ limit reduces to Matone's relation
\cite{Matone}.
\item Krefl's model coincides, in different coordinates, with the double well with a linear quantum
correction of \cite{Koz} and with the deformed anharmonic oscillator of \cite{CKT1,CKT2}. Krefl's
symmetry-breaking parameter is the scaled residue of \cite{CKT2}, which in the ensemble is fixed by the
total filling up to the choice of branch, and the Whitham flow of \cite{Koz} is the rescaling of $\hbar$.
Krefl's relation and the parametric P/NP relation of \cite{CKT1} are therefore the same relation. When
the symmetry-breaking parameter is of order $1/\hbar$, the quantum B-period of the ensemble reproduces
the classical instanton action of the tilted double well, and its logarithmic part comes from the Mehta
integral.
\item Relations of Krefl's type also exist for the quartic and cubic anharmonic oscillators, with a power of
the harmonic frequency as the deformation parameter. The modified relation of \cite{Koz} for a quadratic
quantum correction follows from the same rescaling.
\item For the quartic ensemble the spectral curve has genus two. The scaling identity leads to a flow
relation which reproduces the genus-two relation of \cite{Koz}, including its normalization, and the same
relations were obtained independently from the Whitham construction in \cite{KKK}. In quantum
mechanics the two quantized moduli are derivatives of a single function, and the non-perturbative
functions defined in this way agree with the WKB action across the barrier, including the logarithmic
terms.
\item For the symmetric triple well the leading splitting of the outer doublets is known from the
parity-resolved analysis of Sato and Tanaka \cite{ST2}. The ensemble predicts the first two relative
corrections to the splitting of the lowest outer doublet, which we test by grid diagonalization and by
parity-resolved shooting. Since the potential is
symmetric, these tests probe the relations on the slice where they reduce to genus one \cite{KKK}.
\item We also consider the Gaussian ensemble, where the inhomogeneous term can be computed exactly, the
Mathieu equation, related to $SU(2)$ gauge theory \cite{Krefl2}, and logarithmic potentials, where the
residues scale together with $\hbar$. For the resonant tilted double well, whose curve has such a
residue, Krefl's non-perturbative function reproduces the numerically computed level splittings.
\end{itemize}

The rest of this paper is organized as follows. In section 2, we review Krefl's construction. In
section 3, we derive the scaling identity and discuss its consequences. In section 4, we discuss relations
of Krefl's type in quantum mechanics and show that Krefl's model coincides with the models of \cite{Koz}
and \cite{CKT1,CKT2}. In section 5, we consider the Gaussian ensemble, the quartic potential and
logarithmic potentials. We conclude with a few remarks and open problems in the last section. The large $N$ limit,
further genus-one examples, the Mathieu equation, the comparison with other genus-two relations, a
remark on the instanton sectors and the expansions used in the text are collected in the appendices.

\section{Krefl's construction}

\begin{figure}[htb]
\centering
\begin{tikzpicture}
\begin{axis}[name=l,width=0.46\textwidth,height=4.6cm,xmin=-1.05,xmax=1.05,ymin=-0.13,ymax=0.13,
  axis lines=middle,xlabel={$x$},ylabel={$W(x)$},xtick=\empty,ytick=\empty,clip=false,
  every axis x label/.style={at={(current axis.right of origin)},anchor=west},
  every axis y label/.style={at={(current axis.north)},anchor=south}]
\node[font=\small,anchor=north west] at (rel axis cs:0,1) {(a)};
\addplot[black,thick,no markers,domain=-1:1,samples=200]{x^3/3-x/4};
\addplot[only marks,mark=*,mark size=1.1pt,blue] coordinates {(0.42,0) (0.47,0) (0.5,0) (0.53,0) (0.58,0)};
\addplot[only marks,mark=*,mark size=1.1pt,red] coordinates {(-0.58,0) (-0.53,0) (-0.5,0) (-0.47,0) (-0.42,0)};
\node[blue,font=\scriptsize,anchor=north] at (axis cs:0.5,-0.015) {$N^+$};
\node[red,font=\scriptsize,anchor=north] at (axis cs:-0.5,-0.015) {$N^-$};
\node[font=\scriptsize,anchor=south] at (axis cs:0.5,0.012) {$x_*^+$};
\node[font=\scriptsize,anchor=south] at (axis cs:-0.5,0.012) {$x_*^-$};
\end{axis}
\begin{axis}[at={($(l.east)+(1.3cm,0)$)},anchor=west,width=0.46\textwidth,height=4.6cm,xmin=-1.05,xmax=1.05,ymin=-0.012,ymax=0.08,
  axis lines=middle,xlabel={$x$},ylabel={$\frac12W'(x)^2$},xtick=\empty,ytick=\empty,clip=false,
  every axis x label/.style={at={(current axis.right of origin)},anchor=west},
  every axis y label/.style={at={(current axis.north)},anchor=south}]
\node[font=\small,anchor=north west] at (rel axis cs:0,1) {(b)};
\addplot[black,thick,no markers,domain=-0.8:0.8,samples=200]{0.5*(x^2-0.25)^2};
\node[font=\scriptsize,anchor=north] at (axis cs:0.5,-0.002) {$x_*^+$};
\node[font=\scriptsize,anchor=north] at (axis cs:-0.5,-0.002) {$x_*^-$};
\end{axis}
\end{tikzpicture}
\caption{(a) The cubic superpotential (\ref{Z}) at $\delta=1$ with its critical points
$x_*^\pm=\pm\frac12$, around which the two groups of eigenvalues are placed, with
$\beta N^\pm=\pm N+s^\pm$. The point $x_*^-$ is a maximum of $W$, and in Krefl's limit the corresponding
filling is formally negative. (b) The corresponding double-well potential of the quantum mechanical
problem, whose wells sit at the same points. The rescaling $\lambda=\delta^{1/2}\mu$ of section
\ref{sec:scaling} maps the critical points $\pm\sqrt\delta/2$ at general $\delta$ to $\pm\frac12$.}
\label{fig:ens}
\end{figure}
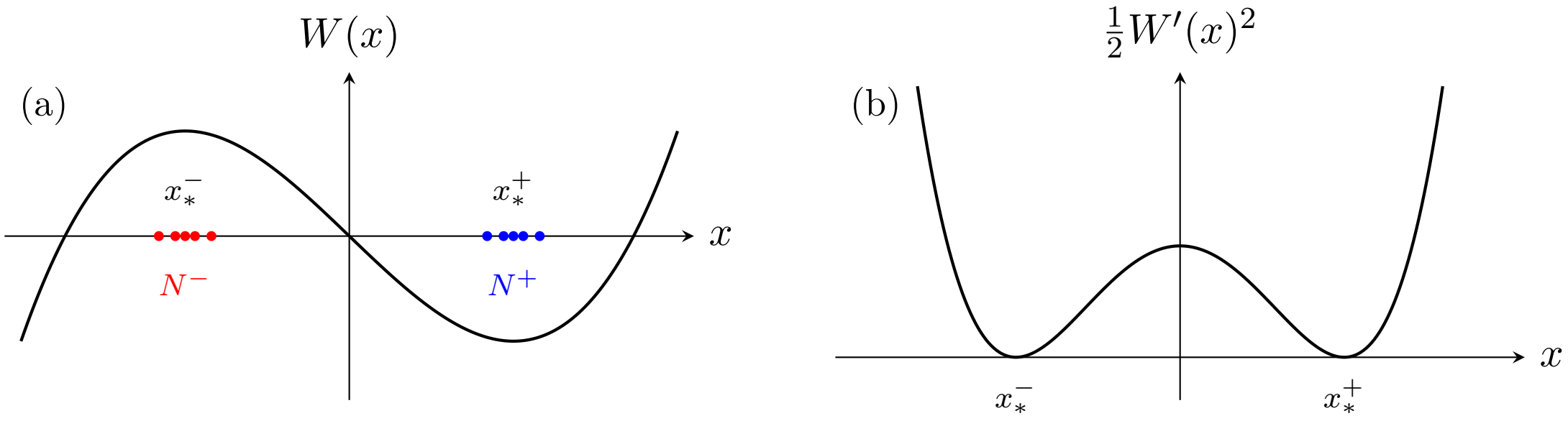

In this section, we review the setup of \cite{Krefl1}.\footnote{In this paper we use the same
notation as in \cite{Krefl1}, with a few exceptions introduced below.} The point of departure is the
$\beta$-ensemble
\begin{equation}\label{Z}
Z(N,g_s;\delta)=\int[d\lambda]\,\Delta(\lambda)^{2\beta}\,
e^{-\frac{\beta}{g_s}\sum_{i=1}^N W(\lambda_i)},\qquad
W(x)=\frac13x^3-\frac{\delta}{4}x ,
\end{equation}
where $\Delta(\lambda)$ stands for the Vandermonde determinant. In the two-cut phase $N^\pm$ eigenvalues
are distributed around the critical points $x_*^\pm=\pm\sqrt\delta/2$, see figure \ref{fig:ens}. The quantum mechanics limit is
defined as $F_Q(N,\hbar)=\lim_{\beta\to0}\beta\log Z(N/\beta,\beta\hbar)$, with
$\beta N^\pm=\pm N+s^\pm$ and $s^+-s^-=1+j$. For our later purposes it is convenient to introduce the
following notation
\begin{equation}
\F(N,\delta,\hbar):=F_Q(N,\delta,-\hbar/2),\qquad B:=1+j+2N,\qquad \sigma:=s^++s^- .
\end{equation}

The two key statements of \cite{Krefl1} are a relation between the energy and the free energy, which
Krefl regards as an ensemble analogue of Matone's relation in $\mathcal N=2$ gauge theory
\cite{Matone}, and a quantum special geometry relation. They have the following form
\begin{equation}\label{Matone}
E_p=-4\hbar\,\frac{\partial\F}{\partial\delta},\qquad
\PB:=\frac{\partial\F}{\partial N}=A(N,\delta)+a(N),
\end{equation}
where $a(N)$ collects the $\delta$-independent part \cite{Krefl1},
\begin{equation}\label{a}
a(N)=\big(N-s^--\tfrac12\big)\pi i+B\log\!\Big(\!-\frac{\hbar}{2}\Big)
+\log\frac{\Gamma(1+N+s^+)}{\Gamma(1-N+s^-)} .
\end{equation}
The first relation in (\ref{Matone}) was later derived by Krefl for general polynomial potentials,
without using a perturbative expansion \cite{Krefl2}. The perturbative energy takes the form
\begin{align}\nonumber
E_p=&\,B\sqrt{\delta}+\big(2+j^2+6N(1+N)+j(3+6N)\big)\frac{\hbar}{\delta}\\
&-\frac12 B\big(18+4j^2+34N(1+N)+17j(1+2N)\big)\frac{\hbar^2}{\delta^{5/2}}+O(\hbar^3),
\end{align}
and the non-perturbative function reads\footnote{The $O(\hbar)$ term of the corresponding expression in
\cite{Krefl1} contains sign and bracket misprints. Here we give the corrected expression.}
\begin{align}\nonumber
A=&-\frac{\delta^{3/2}}{3\hbar}-\frac32 B\log\delta
-\frac{1}{6\delta^{3/2}}\big(35+21j^2+102N(1+N)+51j(1+2N)\big)\hbar\\
&+\frac{1}{4\delta^3}B\big(139+41j^2+250N(1+N)+125j(1+2N)\big)\hbar^2+O(\hbar^3).
\end{align}
The $O(\hbar^2)$ term of $A$ is the one given in \cite{Krefl1}. We verified it by an independent
computation, and higher orders are given in appendix \ref{app:A}. One can write these expressions in terms
of $B$ as follows
\begin{align}
E_p&=B\sqrt\delta+\Big(\frac32B^2+\frac12-\frac12j^2\Big)\frac{\hbar}{\delta}
-\Big(\frac{17}{4}B^3+\frac{19}{4}B-\frac94Bj^2\Big)\frac{\hbar^2}{\delta^{5/2}}+\dots,\\
A&=-\frac{\delta^{3/2}}{3\hbar}-\frac32B\log\delta-\frac{1}{6\delta^{3/2}}
\Big(\frac{51}{2}B^2+\frac{19}{2}-\frac92j^2\Big)\hbar+\dots
\end{align}
Krefl's relation \cite{Krefl1} has the following form
\begin{equation}\label{Krefl}
\frac1\hbar\frac{\partial E_p}{\partial N}=-4\frac{\partial A}{\partial\delta}
=-4\frac{\partial A_p}{\partial\delta}+2\frac{\delta^{1/2}}{\hbar},
\qquad A_p:=A+\frac{\delta^{3/2}}{3\hbar}.
\end{equation}
The relation (\ref{Krefl}) is the statement that the two derivatives in (\ref{Matone})
commute, $\partial_N E_p=-4\hbar\,\partial_\delta\partial_N\F=-4\hbar\,\partial_\delta A$, since $a(N)$ does not
depend on $\delta$.

For comparison, let us write the P/NP relation in the same variables. Here $\hbar$ plays the role of the
coupling, and the relation reads
\begin{equation}\label{DU}
\frac{\partial E_p}{\partial B}=\frac{3\hbar}{\delta}\Big(B+\hbar\frac{\partial A}{\partial\hbar}\Big).
\end{equation}
With the expansions above it holds through $O(\hbar^2/\delta^{5/2})$, where both sides are equal to
$-\big(\frac{51}{4}B^2+\frac{19}{4}-\frac94j^2\big)\hbar^2\delta^{-5/2}$.

The Matone-type relation has a simple interpretation in the ensemble. The coupling
$t_1=-\delta/4$ multiplies $x$ in $W$, so the Ward identity
$\partial_{t_1}\log Z=-\frac{\beta}{g_s}\langle\sum_i\lambda_i\rangle$ gives
\begin{equation}\label{onepoint}
E_p=\hbar\,\frac{\partial\F}{\partial t_1}=2\lim_{\beta\to0}\beta\Big\langle\sum_i\lambda_i\Big\rangle .
\end{equation}
At leading order the eigenvalues sit at $x_*^\pm$, and one finds
$\beta\langle\sum\lambda_i\rangle\simeq\frac{\sqrt\delta}{2}\big[(N+s^+)-(-N+s^-)\big]=\frac{\sqrt\delta}{2}B$,
which reproduces $E_p\simeq B\sqrt\delta$. In other words, the energy is the first moment of the eigenvalue
distribution.

\section{The scaling identity}\label{sec:scaling}

In this section, we derive the scaling identity from the $\beta$-ensemble and discuss its consequences.
The derivation is a change of variables in the ensemble integral and does not rely on a perturbative
expansion.

\subsection{Derivation}
For $\delta>0$ we rescale the eigenvalues in (\ref{Z}) as $\lambda_i=\delta^{1/2}\mu_i$. Since
$W(\delta^{1/2}\mu;\delta)=\delta^{3/2}W(\mu;1)$, the Vandermonde determinant gives the factor
$\delta^{\beta N(N-1)/2}$ and the measure gives $\delta^{N/2}$. Therefore one obtains
\begin{equation}
Z(N,g_s;\delta)=\delta^{\frac12(N+\beta N(N-1))}\,Z(N,g_s\delta^{-3/2};1).
\end{equation}
This identity holds at finite $N$ and $\beta$.\footnote{We assume that the integration contours are rescaled together with the
eigenvalues, which is possible for $\delta>0$. Strictly speaking, the identity is derived for positive
integers $N^\pm$. In Krefl's limit $\beta N^-=-N+s^-$, so $N^-$ is formally negative and the ensemble is
defined by analytic continuation in $N^\pm$. We use the formal saddle-point
expansion, in which each coefficient at $\delta=1$ is continued in the filling fractions in the same way on
both sides. Then the whole $\delta$-dependence comes from the prefactor and the rescaled coupling. This
prescription concerns the perturbative series. A non-perturbative continuation also requires the contour
and Stokes data.} The total number of eigenvalues is
$N^++N^-=\sigma/\beta$, which does not depend on $N$. In the quantum mechanics limit one ends up with
\begin{equation}\label{scaling}
\F(N,\delta,\hbar)=\frac{\sigma(\sigma+1)}{2}\log\delta+\F\big(N,1,\hbar\,\delta^{-3/2}\big).
\end{equation}
Write $\Eu:=\hbar\partial_\hbar+\frac23\delta\partial_\delta$. Then (\ref{scaling})
has the infinitesimal form
\begin{equation}\label{Euler}
\Eu\,\F=\kappa,\qquad \kappa=\frac{\sigma(\sigma+1)}{3}.
\end{equation}
Below we will only use the fact that $\kappa$ does not depend on $N$.\footnote{$N$-independent
normalizations of $F_Q$, e.g.\ terms dropped in the saddle-point evaluation, can shift the value of
$\kappa$, but not its $N$-independence.} Applying $\partial_N$ and $\partial_\delta$ to (\ref{Euler}), we get
\begin{equation}\label{weights}
\Eu\,\PB=0,\qquad \Eu\,E_p=\tfrac13E_p .
\end{equation}
In other words, the quantum B-period is scale invariant, and $E_p/\sqrt\delta$ is a function of
$\hbar\delta^{-3/2}$ only.

\subsection{The identity for $A$ and the Mehta term}
Since $\PB=A+a$ and $\Eu\,a=\hbar\partial_\hbar a=B$ by (\ref{a}), the first relation in (\ref{weights})
gives
\begin{equation}\label{Aidentity}
\hbar\frac{\partial A}{\partial\hbar}+\frac23\delta\frac{\partial A}{\partial\delta}=-B ,
\end{equation}
which is the identity (\ref{mainresult}). It holds to all orders in $\hbar$. The inhomogeneous term $-B$ comes from the term $B\log(-\hbar/2)$ in $a(N)$, i.e.\ from the Gaussian
(Mehta) normalization of the ensemble.

Conversely, the identity (\ref{Euler}) predicts the $\log\hbar$ term in $a(N)$. Indeed, integrating the
first relation in (\ref{Matone}) over $\delta$ one finds the $\delta$-dependent part of $\F$,
\begin{equation}
\F=-\frac{B\,\delta^{3/2}}{6\hbar}-\frac14\Big(\frac32B^2+\frac{1-j^2}{2}\Big)\log\delta
-\frac{\hbar}{6\delta^{3/2}}\Big(\frac{17}{4}B^3+\frac{19}{4}B-\frac94Bj^2\Big)+\dots+c(N,\hbar).
\end{equation}
The term $-\frac38B^2\log\delta$ contributes $-\frac14B^2$ to $\Eu\F$, which depends on $N$. Therefore it
must be cancelled by a term $\frac14B^2\log\hbar$ in $c(N,\hbar)$, i.e.\ $\partial_Nc\supset B\log\hbar$. This
is precisely the term in (\ref{a}).

\subsection{Krefl's relation and the P/NP relation}
Solving (\ref{Aidentity}) for $\partial_\delta A$ and inserting it into (\ref{Krefl}), one finds\footnote{I would like to thank Kemal Tezgin, Daniel Krefl and Mithat \"Unsal for discussions on this point.}
\begin{equation}
\frac{\partial E_p}{\partial N}=-4\hbar\frac{\partial A}{\partial\delta}
=\frac{6\hbar}{\delta}\Big(B+\hbar\frac{\partial A}{\partial\hbar}\Big)
\quad\Longleftrightarrow\quad
\frac{\partial E_p}{\partial B}=\frac{3\hbar}{\delta}\Big(B+\hbar\frac{\partial A}{\partial\hbar}\Big),
\end{equation}
which is the P/NP relation (\ref{DU}). The argument can be reversed, so the two relations are
equivalent. Krefl's relation follows from the two relations (\ref{Matone}), and the
P/NP relation follows from Krefl's relation and the scaling identity (\ref{Euler}).

In terms of the quantum B-period the relation has no inhomogeneous term. Using $\Eu\,\PB=0$ instead of (\ref{Aidentity}) one finds
\begin{equation}\label{noB}
\frac{\partial E_p}{\partial B}=\frac{3\hbar^2}{\delta}\,\frac{\partial\PB}{\partial\hbar} ,
\end{equation}
where the derivative is taken at fixed $N$, $\delta$ and $j$. We will come back to this form in section
\ref{sec:qcdw}.

\subsection{An $\hbar$-version of the Matone relation}
One can also use (\ref{Euler}) to trade $\delta\partial_\delta$ for $\hbar\partial_\hbar$ in (\ref{Matone}).
This leads to
\begin{equation}\label{hMatone}
E_p=\frac{6\hbar}{\delta}\Big(\hbar\frac{\partial\F}{\partial\hbar}-\kappa\Big).
\end{equation}
The energy is therefore given by the $\hbar$-derivative of the ensemble free energy, and the P/NP
relation is the $N$-derivative of (\ref{hMatone}). In the large $N$ limit this relation reduces to
Matone's relation \cite{Matone}, see appendix \ref{app:largeN}.

\section{Krefl's relation in quantum mechanics}

The argument of the previous section suggests that a relation of Krefl's type should exist for any
genus-one potential with a single scaling, even without a matrix model realization. In this section, we
first check this for the quartic and cubic anharmonic oscillators studied in \cite{JSZJ,GT,GT2}, and then
come back to Krefl's model itself. This model coincides with the quantum-corrected double
well of \cite{Koz} and with the deformed anharmonic oscillator of \cite{CKT1,CKT2}. Since the quartic
oscillator is not of the form $(W')^2$, no $\beta$-ensemble derivation is available for it, and the
statements of sections \ref{sec:quartic} and \ref{sec:flowK} are purely quantum mechanical. As in
\cite{Krefl1}, we work with the energy divided by $\hbar$, $\varepsilon:=E/\hbar$.\footnote{For the oscillators $B=N+\frac12$, while in the ensemble
$B=1+j+2N$.}

\subsection{Quartic oscillator}\label{sec:quartic}
Consider the Hamiltonian
\begin{equation}
H=-\frac{\hbar^2}{2}\frac{d^2}{dq^2}+\frac{\delta}{2}q^2+G\,q^4,\qquad \delta=\omega^2 .
\end{equation}
After the rescaling $q=(\hbar/\omega)^{1/2}y$ one finds that $\varepsilon$ takes the form
\begin{equation}
\varepsilon=\sqrt\delta\,E_4(B,g),\qquad g=\frac{\hbar G}{\delta^{3/2}},\qquad B=N+\frac12,
\end{equation}
where $E_4(B,g)$ stands for the energy of $H_4=-\frac12\partial_q^2+\frac12q^2+gq^4$ \cite{JSZJ}. The
exact quantization condition below describes the resonances of the quartic oscillator at $g<0$. We
continue $g$ to the negative axis through the lower half-plane, and $G$ in the logarithm below is
continued in the same way. The exact quantization condition has the form \cite{JSZJ,GT}
\begin{equation}
\frac{1}{\Gamma(\frac12-B)}=\frac{1}{\sqrt{2\pi}}\Big(\frac4g\Big)^{B}e^{-A_4(B,g)} ,
\end{equation}
with the non-perturbative function $A_4(B,g)=-\frac{1}{3g}+O(g)$. The explicit expansions of $E_4$ and
$A_4$ are collected in appendix \ref{app:exp}. In the variables $(\delta,\hbar)$ the prefactor becomes
$(4/g)^B=(4/\hbar)^B(\delta^{3/2}/G)^B$. Following \cite{Krefl1}, we move the $\delta$-dependent part
into the non-perturbative function and introduce
\begin{equation}
A(N,\delta,\hbar):=A_4\big(B,\hbar G\delta^{-3/2}\big)-\frac32B\log\delta+B\log G .
\end{equation}
This function satisfies the same identity as in the cubic ensemble,
$\hbar\partial_\hbar A+\frac23\delta\partial_\delta A=-B$. Then the P/NP relation for the quartic oscillator,
$\partial_BE_4=3g\,(B+g\,\partial_gA_4)$ \cite{AHS,GT}, is equivalent to
\begin{equation}\label{Kreflquartic}
\frac1\hbar\frac{\partial\varepsilon}{\partial N}=-2G\,\frac{\partial A}{\partial\delta} .
\end{equation}
This is the analogue of Krefl's relation (\ref{Krefl}) for the quartic oscillator, with the frequency
squared $\delta=\omega^2$ playing the role of Krefl's parameter. It is the known P/NP
relation written in terms of the frequency. We checked (\ref{Kreflquartic}) explicitly through
$O(\hbar^4)$, see appendix \ref{app:exp}. Krefl's logic can also be followed in the opposite direction.
Integrating $-\frac1{2G\hbar}\partial_N\varepsilon$ over $\delta$ reproduces $A$ term by term, up to a function independent of $\delta$. The normalization chosen above fixes this freedom and supplies the term $B\log G$.

The same steps apply to the cubic oscillator $V=\frac12\omega^2q^2+Gq^3$, where the relevant parameter is
$t=\omega^4$ and one finds the relation (\ref{Kreflcubic}) given in appendix \ref{app:cubic}. The two cases
fit one pattern. For $V=\frac12\omega^2q^2+Gq^M$ with $M=3,4$, the parameter is
$t=\omega^{4/(M-2)}$ and
\begin{equation}\label{Kreflgen}
\frac1\hbar\frac{\partial\varepsilon}{\partial N}=\frac{4\,G^{2/(M-2)}}{(M+2)\,S}\,\frac{\partial A}{\partial t},
\end{equation}
where $S=-\frac13$ for $M=4$ and $S=\frac{2}{15}$ for $M=3$, in the conventions of \cite{GT}. Krefl's double well also fits this pattern,
since there $\delta=\omega^2$, as for the quartic oscillator. The relation (\ref{Kreflgen}) is derived from the
P/NP relation and therefore applies only to the genus-one cases.\footnote{For $M\ge5$ the same rescaling
argument goes through, since there is still a single scaling. Then a relation of the form (\ref{Kreflgen})
holds if and only if the P/NP relation holds. Since the latter fails for the quintic and sextic
oscillators \cite{GT}, so does the former. The modified relation for these oscillators is given in
\cite{G2}. The failure is related to the higher genus of
the spectral curve and not to the choice of parameter.}

\subsection{Relation to the flow formula of Koz\c{c}az}\label{sec:flowK}
The relations (\ref{Krefl}), (\ref{Kreflquartic}) and (\ref{Kreflcubic}) can be written in a uniform way.
Let $A_{-1}$ denote the $O(\hbar^{-1})$ term of $A$, i.e.\ the instanton action divided by $\hbar$, and let
$\omega$ be the harmonic frequency at the minimum. In each case the parameter $t$ enters $A_{-1}$ only
through the action, and one finds
\begin{equation}\label{flow}
\frac{\partial\varepsilon}{\partial B}=\omega\,\frac{\partial_tA}{\partial_tA_{-1}} .
\end{equation}
Indeed, for the quartic oscillator $A_{-1}=-\frac{\delta^{3/2}}{3\hbar G}$ and $\omega=\sqrt\delta$, so the
right-hand side equals $-2\hbar G\,\partial_\delta A$, which is (\ref{Kreflquartic}). For the cubic
oscillator $A_{-1}=\frac{2\,t^{5/4}}{15\,\hbar G^2}$ and $\omega=t^{1/4}$, which gives (\ref{Kreflcubic}).
For Krefl's ensemble one should set $\varepsilon=E_p$.\footnote{In the conventions of \cite{Krefl1} the
energy divided by $\hbar$ is $E_p/2$ and $B$ is twice the usual one, so that the two factors of two cancel
in $\partial\varepsilon/\partial B$.} Then $A_{-1}=-\frac{\delta^{3/2}}{3\hbar}$, $\omega=\sqrt\delta$ and
$\partial_B=\frac12\partial_N$, which gives (\ref{Krefl}). Equivalently, the coefficient in (\ref{Kreflgen}) is
$\omega/(\hbar\,\partial_tA_{-1})$.

The relation (\ref{flow}) has the same form as the flow formula
$\partial E/\partial B=\omega\,\widehat{\mathcal V}\mathcal A/\widehat{\mathcal V}\mathcal S$ proposed by
Koz\c{c}az \cite{Koz}, with the lifted vector field $\widehat{\mathcal V}=\partial_t$ at fixed
$B$ and $A_{-1}$ in the role of the scaled instanton action.\footnote{The normalizations of $\mathcal A$ and
$\mathcal S$ in \cite{Koz} differ from ours. We compare only the form of the relation.} The appearance of
the frequency in the coefficients of the P/NP relation was observed earlier by Misumi and Pazarba\c{s}\i{}
\cite{MP}. In \cite{Koz} the frequency of the harmonic vacuum is set to one by the choice of the potential,
or it appears as a function of the coupling through quantum corrections to the potential, and the flows
are along the coupling and the shape parameter. Here the flows are along the frequency itself. The
relations (\ref{Krefl}), (\ref{Kreflquartic}) and (\ref{Kreflcubic}) are consistent with the flow formula in
this direction. They follow from the P/NP relation and the scaling identity, and we did not match the
normalizations of \cite{Koz}, so they are not an independent test of it.

\subsection{Krefl's model as a quantum-corrected double well}\label{sec:qcdw}
Krefl's model has appeared in the recent literature in a different form. The Schr\"odinger equation of
\cite{Krefl1} reads
\begin{equation}
-\frac{\hbar^2}{2}\Psi''(x)+\Big(\frac12\Big(x^2-\frac14\Big)^2-\hbar\,j\,x\Big)\Psi(x)=\frac{\hbar E}{2}\Psi(x) .
\end{equation}
After the shift $x=z-\frac12$ the potential becomes $\frac12z^2(z-1)^2-\hbar j z$, up to a constant. This
is the double-well potential with a linear quantum correction,
\begin{equation}
U(z;g)=\frac12z^2(z-1)^2+g\,\alpha\,z ,
\end{equation}
considered by Koz\c{c}az \cite{Koz}, with $g=-\hbar$ and $\alpha=-j$.\footnote{The sign of
$\hbar$ is the one already noted in \cite{Krefl1}, where the energies agree with the standard ones under
$\hbar\to-\hbar$. Accordingly, the Schr\"odinger equation above should be understood at the level of formal
series. The perturbative energy is even in $j$ at fixed $B$, and the sign of $\alpha$ is fixed by comparing
the perturbative functions and the logarithmic terms of the periods, see section \ref{sec:largej}. Note
that the reflection $z\to1-z$ exchanges the two wells and changes the sign of the linear term.} The
dictionary between the two descriptions is the following.
\begin{itemize}
\item The perturbative functions are related by $B=2B_{\rm K}-\alpha$, where $B_{\rm K}=N+\frac12$ denotes
the perturbative period of \cite{Koz}, and the energies by
$E_{\rm K}(B_{\rm K},g,\alpha)=\frac12E_p\big|_{\hbar=-g,\,\delta=1}+\frac\alpha2$.
\item The quantum residue of \cite{Koz} is $R_q=-i\alpha=ij$ in these conventions. In the ensemble the
first relation in (\ref{Matone}) requires $j^2=(\sigma-1)^2$, where $\sigma=\beta(N^++N^-)$ is the scaled total
filling. The total filling therefore fixes $j$ up to the choice of branch, $j=\pm(\sigma-1)$.
\item The flow of \cite{Koz} for this potential is generated by $g\partial_g$ at fixed $\alpha$, lifted to
fixed $B_{\rm K}$. In the ensemble this is $\hbar\partial_\hbar$ at fixed $N$, $\delta$ and $j$.
\item The dual quantum period $\mathcal A$ of \cite{Koz} is the quantum B-period $\PB$. Its relation to
the instanton function, $\mathcal A=A+(2B_{\rm K}-\alpha)\log\frac g2+C(B_{\rm K},\alpha)$ \cite{Koz}, is the relation $\PB=A+a(N)$ with $a(N)$ given in (\ref{a}).
\end{itemize}
With this dictionary the flow relation of Koz\c{c}az for this potential \cite{Koz},
\begin{equation}
\frac{\partial E_{\rm K}}{\partial B_{\rm K}}=-3g^2\,\frac{\partial\mathcal A}{\partial g}\bigg|_{B_{\rm K},\alpha},
\end{equation}
is the relation (\ref{noB}) at $\delta=1$. Its form in terms of the instanton function,
$\partial_{B_{\rm K}}E_{\rm K}=-3g\,(2B_{\rm K}-\alpha+g\,\partial_gA)$ \cite{Koz}, is the P/NP
relation (\ref{DU}).

Thus for Krefl's model the Whitham flow of \cite{Koz} is the
rescaling of $\hbar$ at fixed filling fractions and fixed total filling. Conversely, the
results of \cite{Koz} provide a geometric derivation of the relations which in \cite{Krefl1} and in section
3 were obtained from the ensemble. Here the residue of the classical momentum is
proportional to $g$, i.e.\ the residue scales together with $\hbar$. The same happens for the logarithmic
potentials of section \ref{sec:log}.

\subsection{Relation to the deformed anharmonic oscillator}\label{sec:ckt}
The model of the previous subsection is in turn equivalent to the deformed anharmonic oscillator
\begin{equation}\label{CKTpot}
V(q;\eta)=\frac12q^2-\eta\,q^3+\frac12q^4
\end{equation}
of \c{C}avu\c{s}o\u{g}lu, Koz\c{c}az and Tezgin \cite{CKT1,CKT2}.\footnote{The tilted double well
considered by Misumi and Pazarba\c{s}\i{} \cite{MP} belongs to the same family.} Indeed, any quartic
potential with a harmonic minimum can be brought to the form (\ref{CKTpot}) by a shift and a rescaling of
the coordinate. Let $r$ be the minimum of $U(z;g)=\frac12z^2(z-1)^2+g\alpha z$, i.e.\
$r(r-1)(2r-1)=-g\alpha$, and let $\omega^2=U''(r)=6r^2-6r+1$. Then the substitution $z=r+\omega q$ gives
$U=U(r)+\omega^4V(q;\eta)$, and one finds
\begin{equation}\label{CKTmap}
\eta=\frac{1-2r}{\omega},\qquad g_e=\frac{g}{\omega^3},\qquad
E_{\rm K}(B_{\rm K},g,\alpha)=\omega\,E_{\rm CKT}(B_{\rm K},g_e,\eta)+\frac{U(r)}{g},
\end{equation}
where $E_{\rm CKT}$ stands for the energy of (\ref{CKTpot}) with the coupling $g_e$.\footnote{As a by-product one
finds $\omega=1+3g\alpha-\frac{21}{2}g^2\alpha^2+\dots$, in agreement with \cite{Koz}.}
The residue of the classical momentum of (\ref{CKTpot}) at infinity is
$R(\eta)=\frac12\eta(1-\eta^2)$, up to a factor of $i$, and one finds
\begin{equation}
\alpha=\frac{R(\eta)}{g_e}
\end{equation}
exactly. Krefl's symmetry-breaking parameter $j$ is the scaled residue of \cite{CKT2}, and
the symmetric double well $j=0$ corresponds to $\eta=1$.

\begin{figure}[htb]
\centering
\begin{tikzpicture}[font=\small,
  box/.style={draw,rounded corners,align=center,inner sep=4pt,text width=3.9cm},
  mbox/.style={draw,rounded corners,align=center,inner sep=3pt,text width=3.5cm},
  arr/.style={-{Latex[length=2mm]},thick},
  dbl/.style={{Latex[length=2mm]}-{Latex[length=2mm]},thick},
  lab/.style={font=\scriptsize,fill=white,inner sep=1pt}]
\node[box] (ens) at (-4.0,0) {$\beta$-ensemble (\ref{Z})\\ cubic $W$, fillings $N^\pm$};
\node[box] (sc) at (4.0,0) {scaling identity (\ref{Euler})\\ $\Eu\F=\kappa$};
\draw[arr] (ens) -- node[lab,above=2pt]{exact rescaling $\lambda=\delta^{1/2}\mu$} (sc);
\node[box] (kr) at (-4.0,-1.9) {Krefl's relation (\ref{Krefl})\\ derivative in $\delta$};
\node[box] (pnp) at (4.0,-1.9) {P/NP relation (\ref{DU})\\ derivative in $\hbar$};
\draw[dbl] (kr) -- node[lab,above=2pt]{equivalent by (\ref{Aidentity})} (pnp);
\draw[arr] (ens) -- node[lab,left=2pt]{(\ref{Matone})} (kr);
\draw[arr] (sc) -- (pnp);
\node[mbox] (m1) at (-5.45,-4.25) {Krefl's model\\ $\frac12\big(x^2-\frac14\big)^2-\hbar jx$\\[2pt] relation (\ref{noB})};
\node[mbox] (m2) at (0,-4.25) {double well of \cite{Koz}\\ $\frac12z^2(z-1)^2+g\alpha z$\\[2pt] flow relation};
\node[mbox] (m3) at (5.45,-4.25) {oscillator of \cite{CKT1,CKT2}\\ $\frac12q^2-\eta q^3+\frac12q^4$\\[2pt] parametric P/NP relation};
\draw[dbl] (m1) -- node[lab,above=3pt,align=center]{$g=-\hbar$\\ $\alpha=-j$} (m2);
\draw[dbl] (m2) -- node[lab,above=3pt]{$z=r+\omega q$} (m3);
\draw[arr] (kr.south) -- node[lab,left=2pt]{$\delta=1$} (m1.north);
\node[font=\footnotesize] at (0,-5.6) {$j=-\alpha=-R(\eta)/g_e,\qquad j^2=[\beta(N^++N^-)-1]^2$};
\end{tikzpicture}
\caption{The relations discussed in sections \ref{sec:scaling}, \ref{sec:qcdw} and \ref{sec:ckt}. The scaling
identity, which follows from an exact rescaling of the eigenvalues, makes Krefl's relation and the P/NP
relation equivalent. Krefl's model, the double well with a linear quantum correction of \cite{Koz} and the
deformed anharmonic oscillator of \cite{CKT1,CKT2} are the same family of quartic potentials in different
coordinates, and the corresponding relations are the same relation.}
\label{fig:map}
\end{figure}
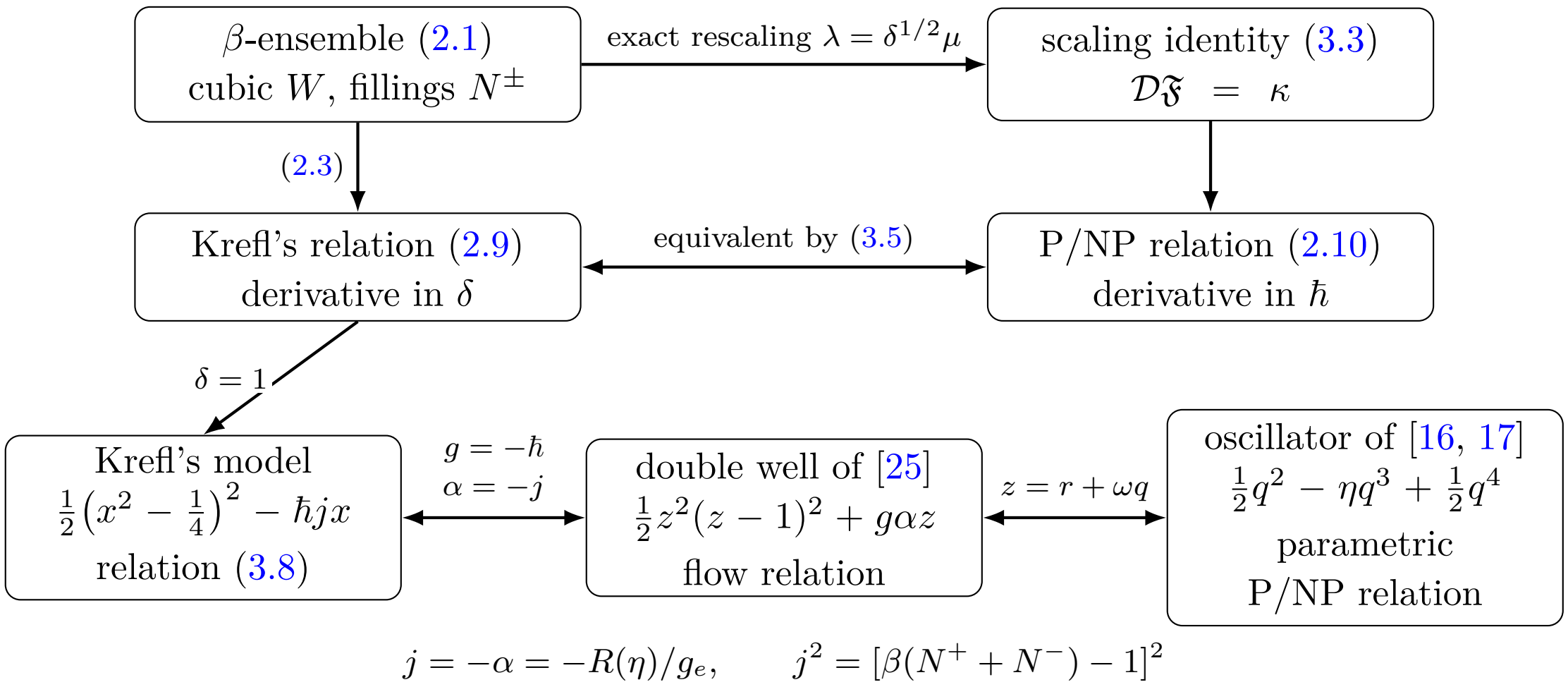

The flow $g\partial_g$ at fixed $\alpha$ preserves the scaled residue. Therefore, in the variables $(g_e,\eta)$
it must be proportional to the vector field $(3\eta^2-1)g_e\partial_{g_e}+\eta(\eta^2-1)\partial_\eta$ of
\cite{CKT1,Koz}. Indeed, using (\ref{CKTmap}) one finds
\begin{equation}
g\partial_g\Big|_{\alpha}=\frac{1}{2\omega^2}\Big((3\eta^2-1)\,g_e\partial_{g_e}+\eta(\eta^2-1)\,\partial_\eta\Big).
\end{equation}
Recall that the flow relation for the deformed anharmonic oscillator \cite{Koz},
\begin{equation}
\frac{\partial E_{\rm CKT}}{\partial B}=-\frac32g_e\Big((3\eta^2-1)g_e\partial_{g_e}+\eta(\eta^2-1)\partial_\eta\Big)\mathcal A ,
\end{equation}
is the parametric P/NP relation of \cite{CKT1} written in terms of the quantum period. In the variables
$(g,\alpha)$ it becomes $\partial_{B_{\rm K}}E_{\rm K}=-3g^2\,\partial_g\mathcal A$. Therefore Krefl's
relation, the relation (\ref{noB}) and the parametric P/NP relation of \cite{CKT1} are the same
relation, written in different coordinates on the two-parameter family of quartic potentials, see
figure \ref{fig:map}. The
coordinates natural for the ensemble are $\hbar$ and the scaled residue $j$, and in these coordinates the
coefficients of the relation do not depend on the residue. The deformed anharmonic oscillator at finite
$\eta\neq1$ corresponds to $j\sim1/\hbar$, i.e.\ to a scaled total filling $\sigma$ of order $1/\hbar$. The same argument
applies to the second example of \cite{Koz}, the double well with a quadratic quantum correction, and
reproduces the modified relation found there, see appendix \ref{app:quad}.

\subsection{Large $j$ and the classical instanton action}\label{sec:largej}
The identification of $j$ with the scaled residue can be tested in the regime $j\sim1/\hbar$, where the
linear term of the potential becomes classical. We keep $\tau:=\hbar j=g\alpha$ fixed. Then the
instanton action depends on $\tau$. It was computed in closed form by Koz\c{c}az \cite{Koz},
\begin{equation}\label{Scl}
S_{cl}(\tau)=\frac\omega3+2\tau\log\frac{\omega+1-2r}{\sqrt{2r(r-1)}}\pm i\pi\tau
=\frac13+\tau\Big(1+\log\frac2\tau\Big)\pm i\pi\tau+\frac72\tau^2-\frac{41}{4}\tau^3+\frac{1151}{24}\tau^4+\dots,
\end{equation}
where $r$ and $\omega$ are defined in section \ref{sec:ckt} with $g\alpha=\tau$.

On the ensemble side the instanton action is the leading term of the quantum B-period, i.e.\
$-\hbar\,\PB\to S_{cl}$ at $\delta=1$. For $j\sim1/\hbar$ there are two types of contributions of order
$1/\hbar$ to $\PB=A+a(N)$. The first one comes from the terms of the highest degree in $j$ in each order of
$A$. Recall that $B=1+j+2N$. Then the expansion of section 2 gives
\begin{equation}
A=-\frac{1}{3\hbar}-\frac72\,j^2\hbar+\frac{41}{4}\,j^3\hbar^2+\dots
=-\frac1\hbar\Big(\frac13+\frac72\tau^2-\frac{41}{4}\tau^3+\dots\Big),
\end{equation}
up to terms of lower degree in $j$. The second one comes from $a(N)$ given in (\ref{a}). With $s^-=-j$ the
Stirling formula for $\log\Gamma(1-N+s^-)$, together with the term $B\log(-\hbar/2)$, gives
$-\frac1\hbar\tau\big(1+\log\frac2\tau\big)$, and the term $(N-s^--\frac12)\pi i$ gives
$\frac{1}{\hbar}i\pi\tau$. Therefore one ends up with
\begin{equation}
-\hbar\,\PB=\frac13+\tau\Big(1+\log\frac2\tau\Big)-i\pi\tau+\frac72\tau^2-\frac{41}{4}\tau^3+O(\tau^4)+O(\hbar),
\end{equation}
in agreement with (\ref{Scl}). In other words, the classical instanton action of the tilted double well is
obtained by resumming the terms of the highest degree in $j$ of Krefl's function $A$, while its
logarithmic part and the term $\pm i\pi\tau$ come from the Mehta integral. It seems that the latter term is
responsible for the monodromy of the instanton action discussed in \cite{CKT2,MP}, which in the ensemble
is the reflection property of the $\Gamma$-function.

This agreement checks the dictionary of the previous subsections on the non-perturbative side.
Conversely, (\ref{Scl}) predicts the terms of the highest degree
in $j$ of $A$ to all orders. To test this, we computed the function $A$ of Krefl's model through
$O(\hbar^5)$, using Krefl's relation (\ref{Krefl}) and the perturbative energy obtained by the hypervirial
method. The result is given in appendix \ref{app:A}. Its terms of the highest degree in $j$ agree with
(\ref{Scl}) through $O(\tau^6)$.

Consider now the relation (\ref{noB}) in this regime. At leading order one has
$\partial E_p/\partial B\to\omega(\tau)$, the frequency at the minimum of the tilted potential, and
$\hbar^2\partial_\hbar\PB\to S_{cl}-\tau\,\partial_\tau S_{cl}$, since the derivative is taken at fixed $j$.
Therefore (\ref{noB}) reduces to
\begin{equation}\label{omegaS}
\omega(\tau)=3\Big(S_{cl}(\tau)-\tau\,\frac{\partial S_{cl}}{\partial\tau}\Big),
\end{equation}
which holds for (\ref{Scl}). Relations of this type between the instanton action, the residue and
the frequency were found by Misumi and Pazarba\c{s}\i{} for the tilted double well \cite{MP} and by
Koz\c{c}az \cite{Koz}. In our setting (\ref{omegaS}) is the classical
limit of the P/NP relation in the regime where the scaled residue is of order $1/\hbar$. Note that the
combination $S-\tau\,\partial_\tau S$ is the one which appears in the generalized P/NP relation of
\cite{CKT2}.

\section{Further examples}

In this section, we discuss several other examples of $\beta$-ensembles and the role played by the
scaling identity in each of them. In the Gaussian ensemble the free energy is known exactly. The quartic
potential leads to a genus-two spectral curve, and here we test the corresponding relations in quantum
mechanics. Finally, logarithmic potentials show how the residues enter the scaling. A second genus-one
example, the Mathieu equation related to $SU(2)$ gauge theory, is discussed in appendix
\ref{app:mathieu}.

\subsection{Gaussian ensemble}\label{sec:gauss}
The simplest example is $W(x)=\frac12x^2$. After the rescaling
$\lambda_i=(g_s/\beta)^{1/2}\mu_i$ the partition function reduces to Mehta's integral,
\begin{equation}
Z(N,g_s)=\Big(\frac{g_s}{\beta}\Big)^{\frac12(N+\beta N(N-1))}(2\pi)^{N/2}\prod_{n=1}^{N}
\frac{\Gamma(1+n\beta)}{\Gamma(1+\beta)} .
\end{equation}
Taking the quantum mechanics limit, i.e.\ replacing $N$ by $N/\beta$ and $g_s$ by $\beta\hbar$, one obtains
the following exact expressions \cite{Krefl1,Krefl2}\footnote{We also checked the limit numerically by evaluating
$\beta\log Z$ at small $\beta$.}
\begin{align}
F_Q(N,\hbar)&=\frac12\big(N^2+N\big)\log\hbar+\frac N2\log2\pi+\int_0^Ndx\,\log\Gamma(1+x),\\ \label{PiG}
\Pi_G:=\frac{\partial F_Q}{\partial N}&=\Big(N+\frac12\Big)\log\hbar+\log\Gamma(1+N)+\frac12\log2\pi .
\end{align}
Here there is only one cut, and $N$ itself plays the role of the quantum number. The corresponding
Schr\"odinger equation is the harmonic oscillator with $B=N+\frac12$ \cite{Krefl2}. One finds
\begin{equation}\label{Gauss}
\hbar\frac{\partial\Pi_G}{\partial\hbar}=N+\frac12=B ,
\end{equation}
which is an exact version of the inhomogeneous term in (\ref{Aidentity}). The term $-B$ in
the scaling identity is the Jacobian of the Gaussian integral.

After the substitution $\hbar\to-\hbar/2$ used in (\ref{Matone}) one has
\begin{equation}
e^{-\Pi_G}=\frac{1}{\sqrt{2\pi}}\Big(\!-\frac2\hbar\Big)^{B}\frac{1}{\Gamma(\frac12+B)} ,
\end{equation}
which has the form of the Gaussian factors appearing in the exact quantization conditions of
Zinn-Justin and Jentschura \cite{ZJJ1,ZJJ2,JSZJ}. In the two-cut ensemble of section 2 there are
two such factors, with $N^\pm$ eigenvalues, and their difference gives the integration constant (\ref{a}) \cite{Krefl1}. This
suggests that the inhomogeneous term of the scaling identity is the
$\hbar$-weight of the Gaussian factors in the quantization condition. For the quartic and cubic oscillators of section 4 there is one such factor, which gives $-B$, and the
same $B$-term appears in the higher-genus relation of \cite{G2}, while for the periodic potential
of appendix \ref{app:mathieu} there are two of them, which gives $-2B$. In appendix \ref{app:mathieu} we
also show that the same argument relates Krefl's relation for $SU(2)$ gauge theory \cite{Krefl2} to the P/NP relation for
the Sine-Gordon potential \cite{DU1}.

\subsection{Quartic potential and genus two}\label{sec:genus2}
Consider the quartic potential $W(x)=\frac14x^4+t_2x^2+t_1x$ in the three-cut phase, with two
independent filling fractions $N_1$ and $N_2$. In this case the spectral curve has genus two, and the
P/NP relation in its simplest form does not hold \cite{GT,G2}.

\paragraph{Relations in the ensemble.} For
$W(x)=\frac{x^{n+1}}{n+1}+\sum_{k=1}^{n-1}t_kx^k$ the rescaling $\lambda=\rho\mu$ gives
\begin{equation}\label{EulerGen}
\Big(\hbar\partial_\hbar+\sum_{k}w_k\,t_k\partial_{t_k}\Big)\F=\kappa,\qquad w_k=\frac{n+1-k}{n+1},
\end{equation}
so that for the quartic potential $w_1=\frac34$ and $w_2=\frac12$. Recall that the loop equation leads to
the spectral curve $y^2=W'(x)^2-f(x)$, where
\begin{equation}
f(x)\propto\Big\langle\sum_i\frac{W'(x)-W'(\lambda_i)}{x-\lambda_i}\Big\rangle
=\Big\langle\sum_i\big(x^2+x\lambda_i+\lambda_i^2+2t_2\big)\Big\rangle .
\end{equation}
The coefficients of $x$ and $x^0$ are the moments $\langle\sum_i\lambda_i\rangle$ and
$\langle\sum_i\lambda_i^2\rangle+2t_2N_{\rm tot}$, respectively, where $N_{\rm tot}$ is the total number of
eigenvalues. After this shift is removed, the Ward identity relates the two moments to
$u_k:=\hbar\,\partial\F/\partial t_k$, $k=1,2$. Unlike the cubic case, the quantum mechanical
problem contains two parameters fixed by the quantization, namely the energy and the coefficient of the
linear term. At genus two one deals with a two-parameter spectral
problem.\footnote{Krefl noted that the general case, with all coefficients of $f$ free, is less clear
\cite{Krefl2}.}

Write $\Pi^B_i:=\partial\F/\partial N_i=A_i+a_i$, where $a_i$ stands for the $t$-independent
part, and $\ell_i:=\hbar\partial_\hbar a_i$. Then one finds the following relations:
\begin{itemize}
\item $\hbar^{-1}\partial_{N_i}u_k=\partial_{t_k}A_i$ for each cycle and coupling, which generalizes Krefl's
relation;
\item $\partial_{t_l}u_k=\partial_{t_k}u_l$, and the quantum period matrix $\partial_{N_i}\Pi^B_j$ is symmetric,
see \cite{CEM} for the quantum period matrix of the $\beta$-ensemble and \cite{KKK} for its flow;
\item for each cycle, the scaling identity (\ref{EulerGen}) gives
\begin{equation}\label{weighted}
\sum_k w_k\,t_k\,\frac{\partial u_k}{\partial N_i}=-\hbar\Big(\ell_i+\hbar\frac{\partial A_i}{\partial\hbar}\Big).
\end{equation}
\end{itemize}
These are exact statements about the ensemble. The same relations were obtained independently in
\cite{KKK} from the Whitham construction for the general sextic potential. Namely, the first relation of
the list for $t_1$ and $t_2$ and the relation (\ref{weighted}) coincide with their flow equations,
including the normalization, and (\ref{EulerGen}) is the dilation which leaves all quantum periods
invariant. In the ensemble these relations have a common origin: the moduli are derivatives of a single
free energy, the functions $A_i$ describe the transfer of one eigenvalue, and the residue is the total
filling.

The quantum mechanical meaning of these relations relies on the identification of $A_i$ with the
non-perturbative functions, which was established in \cite{Krefl1} only for the cubic potential. For
single-well anharmonic oscillators of higher genus a similar identification with a quantum barrier
period is assumed in \cite{TU,G2}. Below we test this identification.

\paragraph{Test in perturbation theory.} These relations can be tested directly in quantum mechanics,
without using the ensemble. Consider the equation \cite{Krefl2}
\begin{equation}\label{QMg2}
\hbar^2\Psi''(x)=\Big(W'(x)^2-\hbar f_1(x)\Big)\Psi(x),\qquad f_1(x)=\kappa\,x^2+c_1x+c_0 ,
\end{equation}
with $W'(x)=x^3+2t_2x+t_1=\prod_a(x-x_a)$, where $x_a$ are the critical points of $W$. Here $\kappa$ is fixed,
while $c_1$ and $c_0$ are the two parameters fixed by the quantization. They correspond to the moduli
$u_1$ and $u_2$, up to a shift of $c_0$ by a multiple of $t_2$.\footnote{In this subsection we use the
standard sign of $\hbar$. As discussed in section \ref{sec:qcdw}, the expansions of \cite{Krefl1} correspond to
$\hbar\to-\hbar$. Note also that the triple-well Hamiltonians with a term proportional to $\hbar W''$,
considered by Dunne, Sulejmanpasic and \"Unsal \cite{DSU}, are of the form (\ref{QMg2}) with $c_1=0$.} Near
$x_a$ the equation (\ref{QMg2}) is an anharmonic oscillator with frequency $|W''(x_a)|$, and the
perturbative quantization in the well $a$ with the level $n_a$ gives one condition on $c_1$ and $c_0$.
Imposing it in two wells, we computed $c_1$ and $c_0$ through $O(\hbar^2)$ by the hypervirial method, as
functions of $t_1$, $t_2$, $\kappa$ and of the two levels. The results are the following.

\begin{itemize}
\item At leading order $f_1(x_a)=(2n_a+1)|W''(x_a)|$. Define $m_a:=f_1(x_a)/W''(x_a)$ at this order.
Then the Lagrange interpolation formula gives
\begin{equation}\label{lagrange}
f_1(x)=\sum_a m_a\,\frac{W'(x)-W'(x_a)}{x-x_a} ,\qquad \sum_am_a=\kappa ,
\end{equation}
which is the loop equation expression for $f$ with $m_a$ eigenvalues placed at $x_a$. In particular, the residue
$\kappa=\sum_am_a$ is the total filling, and $c_1$ and $c_0$ are given by the moments
$\sum_am_ax_a^k$. For the cubic potential the same formula gives $f_1=\sum_am_a(x+x_a)$ with
$m_\pm=j\pm B$, so that the energy is $B\sqrt\delta$ and the residue is $2j$.
\item The moduli satisfy the integrability condition
\begin{equation}\label{integr}
\frac{\partial c_1}{\partial t_2}=\frac{\partial c_0}{\partial t_1}
\end{equation}
at fixed levels and fixed $\kappa$. We checked (\ref{integr}) at orders $\hbar^0$, $\hbar^1$ and $\hbar^2$.
Hence, to this order, there exists a function $\F$ such that $c_1=\hbar\,\partial_{t_1}\F$ and
$c_0=\hbar\,\partial_{t_2}\F$. This is the quantum mechanical counterpart of the second relation of the list
above.
\item At the first two orders the function $\F$ can be found in closed form,
\begin{equation}\label{F1loop}
\F=\frac1\hbar\Big(\sum_am_aW(x_a)+\kappa\,t_2^2\Big)-\frac12\sum_{a<b}m_am_b\log|x_a-x_b|
+\frac18\sum_a\big(m_a^2+1\big)\log|W''(x_a)|+O(\hbar) .
\end{equation}
The second term is the logarithm of the Vandermonde determinant of the eigenvalues placed at different
critical points, and the third one comes from the Gaussian fluctuations around each critical point, as
in the saddle-point expansion of the ensemble.
\item Define the functions $A_a:=2\big(\partial_{m_a}-\partial_{m_3}\big)\F$, which describe the transfer
of one eigenvalue from the well $3$ to the well $a$. By construction they satisfy the first relation of
the list. From (\ref{F1loop}) one finds
\begin{align}\nonumber
A_a=&\,\frac2\hbar\big(W(x_a)-W(x_3)\big)-\sum_{c\neq a,3}m_c\log\frac{|x_a-x_c|}{|x_3-x_c|}
+(m_a-m_3)\log|x_a-x_3|\\ \label{Aa}
&+\frac12\Big(m_a\log|W''(x_a)|-m_3\log|W''(x_3)|\Big)+O(\hbar),
\end{align}
up to terms independent of $t_k$. The first term is the instanton action between the two wells,
$\frac2\hbar\int W'dx$. Its derivative with respect to $t_k$ is $\frac2\hbar(x_a^k-x_3^k)$, i.e.\ the change
of the $k$-th moment under the tunneling of one eigenvalue. The remaining terms coincide with the first
WKB correction to the action across the barrier, $-\int f_1/W'\,dx=-\sum_cm_c\int dx/(x-x_c)$, where the
integral is cut off at the turning points, at distances of order $(\hbar/|W''(x_a)|)^{1/2}$ from $x_a$ and
$x_3$.
\end{itemize}
Since the equation (\ref{QMg2}) is invariant under the rescaling of section \ref{sec:scaling}, the moduli are homogeneous
functions, and the relation (\ref{weighted}) follows from (\ref{integr}) in the same way as in the
ensemble. Therefore the generalized relation (\ref{weighted}) is verified in quantum mechanics at genus
two up to and including the logarithmic terms of $A_a$.

\begin{figure}[htb]
\centering
\begin{tikzpicture}
\begin{axis}[name=a,width=0.54\textwidth,height=4.8cm,xmin=-1.25,xmax=1.25,ymin=-0.012,ymax=0.095,
  axis lines=left,xlabel={$x$},ylabel={$V(x)$},xtick=\empty,ytick=\empty,
  every axis x label/.style={at={(current axis.right of origin)},anchor=west},
  every axis y label/.style={at={(current axis.north west)},anchor=south},clip=false,
  title={(a)},title style={font=\small}]
\addplot[black,thick,no markers,domain=-1.167:1.167,samples=300]{0.5*x^2*(x^2-1)^2};
\addplot[blue,thick,no markers] coordinates {(-1.088,0.02) (-0.879,0.02)};
\addplot[blue,thick,no markers] coordinates {(0.879,0.02) (1.088,0.02)};
\addplot[gray,dashed,no markers] coordinates {(-0.144,0.01) (0.144,0.01)};
\addplot[gray,dashed,no markers] coordinates {(-0.263,0.03) (0.263,0.03)};
\node[blue,font=\scriptsize] at (axis cs:-1.24,0.02) {$n$};
\node[blue,font=\scriptsize] at (axis cs:1.24,0.02) {$n$};
\node[font=\scriptsize] at (axis cs:-1,-0.008) {$x_1$};
\node[font=\scriptsize] at (axis cs:0,-0.008) {$x_2$};
\node[font=\scriptsize] at (axis cs:1,-0.008) {$x_3$};
\draw[-{Latex[length=1.6mm]},red,thick,dashed] (axis cs:0.87,0.02) -- node[above,font=\scriptsize]{$A_2$} (axis cs:0.27,0.02);
\end{axis}
\begin{axis}[at={($(a.east)+(1.4cm,0)$)},anchor=west,width=0.5\textwidth,height=4.8cm,xmin=-0.95,xmax=0.95,ymin=-0.022,ymax=0.06,
  axis lines=left,xlabel={$x$},ylabel={$U(x)$},xtick=\empty,ytick=\empty,
  every axis x label/.style={at={(current axis.right of origin)},anchor=west},
  every axis y label/.style={at={(current axis.north west)},anchor=south},clip=false,
  title={(b)},title style={font=\small}]
\addplot[black,thick,no markers,domain=-0.7999:0.7419,samples=300]{0.5*(x^2-0.25)^2+0.02*x};
\addplot[blue,thick,no markers] coordinates {(-0.7155,0.02) (-0.1808,0.02)};
\addplot[blue,thick,no markers] coordinates {(0.2842,0.02) (0.612,0.02)};
\addplot[gray,dashed,no markers] coordinates {(-0.6404,0.0) (-0.3605,0.0)};
\node[blue,font=\scriptsize,anchor=east] at (axis cs:-0.72,0.02) {$n_L=1$};
\node[blue,font=\scriptsize,anchor=west] at (axis cs:0.62,0.02) {$n_R=0$};
\node[gray,font=\scriptsize,anchor=east] at (axis cs:-0.65,0.0) {$n_L=0$};
\draw[{Latex[length=1.6mm]}-{Latex[length=1.6mm]},red,thick] (axis cs:-0.3,0.026) to[bend left=35] node[above,font=\scriptsize]{$e^{-A/2}$} (axis cs:0.35,0.026);
\end{axis}
\end{tikzpicture}
\caption{(a) The symmetric triple well (\ref{triple}) for $\hbar=0.02$, with $W'=x(x^2-1)$ and critical points $x_1=-1$,
$x_2=0$, $x_3=1$, which carry $m_1$, $m_2$ and $m_3$ eigenvalues in the sense of (\ref{lagrange}). The levels
$n$ of the outer wells (solid) are degenerate in perturbation theory, while the levels of the middle well
(dashed) are not in resonance with them. The function $A_2=2(\partial_{m_2}-\partial_{m_3})\F$ describes the
transfer of one eigenvalue from the well $3$ to the well $2$ and controls the splitting (\ref{split}).
(b) The tilted double well (\ref{tilted}) for $j=1$ and $g=0.02$. The linear term lifts the right well by
$gj$, so the levels $n_L=n_R+j$ and $n_R$ are degenerate in perturbation theory. Tunneling splits them by
(\ref{tiltsplit}), which is proportional to $e^{-A/2}$.}
\label{fig:wells}
\end{figure}
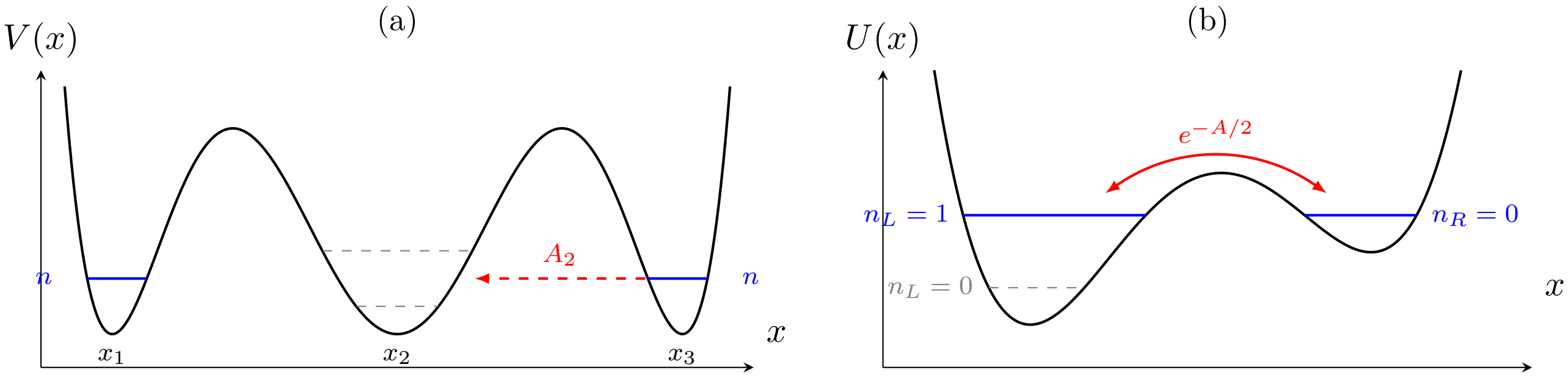

\paragraph{Numerical test.} The higher-order terms of $A_a$ can be tested numerically. Consider
the symmetric triple well
\begin{equation}\label{triple}
-\frac{\hbar^2}{2}\Psi''(x)+\frac12x^2(x^2-1)^2\,\Psi(x)=E\,\Psi(x) ,
\end{equation}
which is (\ref{QMg2}) with $W'=x(x^2-1)$, $\kappa=0$, $c_1=0$ and $c_0=2E/\hbar$, see figure \ref{fig:wells}(a).
Non-perturbative effects in this potential were studied in \cite{ST1,ST2,DSU}, see also \cite{KMPT} for the
inverted triple well, and exact quantization conditions for multi-well potentials were obtained in
\cite{SKMU,BK,TU2}. The levels of the two outer wells are degenerate in
perturbation theory, and they are split by the tunneling through the middle well. Since $\kappa=0$, the
middle well has $m=-2(2n+1)$ when the outer wells are at the level $n$, so it is never in
resonance.\footnote{This is the relation $E^{\rm outer}(B)=E^{\rm inner}(2B)$ between the perturbative
expansions in the outer and inner wells noted in \cite{DSU}. In our language it expresses the vanishing
of the residue.} The action between adjacent minima is
$S_I=\int_0^1x(1-x^2)\,dx=\frac14$, and the splitting of the outer doublets starts at $e^{-2S_I/\hbar}$, the
bion order identified in \cite{DSU}. For the leading exponential sector we make the following ansatz for the parity splitting in
terms of the ensemble barrier period,
\begin{equation}\label{split}
\frac{\Delta E}{\hbar}=C_n\,\hbar^{-3(n+\frac12)}\,\frac{\partial(E/\hbar)}{\partial B}\,e^{-A},\qquad
A=\frac{1}{2\hbar}+A^{(1)}\hbar+A^{(2)}\hbar^2+\dots,
\end{equation}
where $E(B)$ is the perturbative energy of the outer well, $B=n+\frac12$, the constant $C_n$ does not depend
on $\hbar$, and $A$ is the function which describes the transfer of one eigenvalue from the outer to the
middle well. The power of $\hbar$ is the sum of the perturbative functions of the two wells adjacent to the
barrier. The constant $C_n$ is fixed below by the parity-resolved analysis of \cite{ST2}. The
coefficients $A^{(k)}$ follow from the moduli computed in perturbation theory. By
homogeneity the $O(\hbar^{k})$ term of $\F$ is $-\frac{1}{4k}\big(3t_1c_1^{(k+1)}+2t_2c_0^{(k+1)}\big)$, where
$c^{(k)}$ denotes the $O(\hbar^k)$ term of the moduli, and $A$ is its derivative with respect to the levels.
Computing the moduli through $O(\hbar^4)$ one finds
\begin{align}\nonumber
A^{(1)}&=\frac{3}{16}\big(96n^2+96n+31\big),\qquad A^{(2)}=\frac{3}{32}(2n+1)\big(560n^2+560n+277\big),\\
A^{(3)}&=\frac{3}{32}\big(10720n^4+21440n^3+21780n^2+11060n+2251\big). \label{A12}
\end{align}
The leading splitting is known for every $n$. In the parity-resolved analysis of \cite{ST2}, setting $\epsilon=0$, $g^2=\hbar$
and $x=gq$ gives the Hamiltonian (\ref{triple}) divided by $\hbar$.
The difference between the two parities cancels the common term, and the leading splitting is
\[
 \frac{\Delta E}{\hbar}\sim
 \frac{2^{2n+2}}{\pi n!}\big|\Gamma(-2n-\tfrac12)\big|\,
 \hbar^{-3(n+1/2)}e^{-1/(2\hbar)} .
\]
By the reflection formula $|\Gamma(-2n-\tfrac12)|=\pi/\Gamma(2n+\tfrac32)$, and since the frequency of the
outer wells is two, $\partial_B(E/\hbar)=2+O(\hbar)$. Hence in the conventions of (\ref{split}) one has
\begin{equation}\label{Cn}
 C_n=\frac{2^{2n+1}}{n!\,\Gamma(2n+\frac32)} .
\end{equation}
This fixes the normalization independently of the numerical spectrum, while the ensemble gives the
fluctuation coefficients (\ref{A12}).\footnote{A truncated quantization condition for three wells has to be used with care. Let $f=1/\Gamma(1/2-B)$ denote the outer-well factor, $f_2$ the corresponding
middle-well factor and $X$ the exponentially small barrier multiplier.
At an outer-well resonance $f=O(X)$ and $f_2=O(1)$. Thus terms of the form
$f^2 f_2$, $Xf$ and $X^2$ all contribute at the same order. Keeping only the
first two would spuriously identify one parity level with its perturbative value.
Indeed, the results of \cite{ST2} give opposite leading real shifts for the two
members of the lowest outer doublet. A derivation of the fluctuation series (\ref{A12}) from exact WKB
analysis \cite{SKMU,BK} would have to keep this parity information.}

For the lowest outer doublet the leading splitting is
$\Delta E_{\rm lead}=8(\pi\hbar)^{-1/2}e^{-1/(2\hbar)}$. Since $E^{\rm outer}(B)=E^{\rm inner}(2B)$, the energy
derivative in (\ref{split}) can be computed in the middle well. With $x=\sqrt{\hbar}\,q$ one has $V/\hbar=\frac12q^2-\hbar q^4+\frac12\hbar^2q^6$. For the level $b$ of the middle well,
first-order perturbation theory in $q^4$ and $q^6$ and second-order perturbation theory in $q^4$ give
\[
 \frac{E_{\rm inner}(b)}{\hbar}
 = b-\left(\frac32 b^2+\frac38\right)\hbar
   -\left(3b^3+\frac{21}{8}b\right)\hbar^2+O(\hbar^3).
\]
With $b=2B$ one finds $\tfrac12\partial_B(E/\hbar)
=1-3\hbar-93\hbar^2/8+O(\hbar^3)$ at $B=1/2$. Inserting
$A^{(1)}=93/16$ and $A^{(2)}=831/32$ from (\ref{A12}) gives
\begin{equation}\label{gapseries}
 R:=\frac{\Delta E}{\Delta E_{\rm lead}}
 =1-\frac{141}{16}\hbar-\frac{1671}{512}\hbar^2+O(\hbar^3).
\end{equation}
The quadratic coefficient is small because of a cancellation: it is the sum of $-93/8$, $3A^{(1)}$,
$(A^{(1)})^2/2$ and $-A^{(2)}$.

We test (\ref{gapseries}) in two ways. First, we diagonalized the Hamiltonian (\ref{triple}) on a
uniform sinc grid over $[-2,2]$ in double precision. The first and second excited levels form the lowest
outer doublet. The results are given in table \ref{tab:grid}, whose last column isolates the first
relative correction.
\begin{table}[htb]
\centering
\begin{tabular}{ccccc}
$\hbar$ & gap (361 points) & gap (481 points) & $R$ (481 points) & $(1-R)/\hbar$\\ \hline
0.030 & $1.09498\times10^{-6}$ & $1.09498\times10^{-6}$ & 0.72727 & 9.09\\
0.025 & $4.56019\times10^{-8}$ & $4.56019\times10^{-8}$ & 0.77505 & 9.00\\
0.020 & $3.6402\times10^{-10}$ & $3.6402\times10^{-10}$ & 0.82128 & 8.94
\end{tabular}
\caption{Splitting of the lowest outer doublet of (\ref{triple}) from grid diagonalization.}
\label{tab:grid}
\end{table}
The last column approaches $141/16=8.8125$. At $\hbar=0.020$ the 481-point result also agrees
with \cite[table~I]{ST2}, whose entry for $\omega=50$ has to be multiplied by $\hbar^2$.

\begin{figure}[htb]
\centering
\begin{tikzpicture}
\begin{axis}[name=l,width=0.47\textwidth,height=5cm,xmin=0,xmax=0.034,ymin=8.75,ymax=9.15,
  xlabel={$\hbar$},ylabel={$(1-R)/\hbar$},tick label style={font=\scriptsize},label style={font=\small},
  scaled x ticks=false,xtick={0,0.01,0.02,0.03},xticklabel style={/pgf/number format/fixed,/pgf/number format/precision=3},title={(a)},title style={font=\small}]
\addplot[gray,dashed,domain=0:0.034] {141/16};
\addplot[only marks,mark=square*,mark size=1.6pt,blue] coordinates {(0.030,9.09) (0.025,9.00) (0.020,8.94)};
\addplot[only marks,mark=*,mark size=1.6pt,red] coordinates {(0.014286,8.8854) (0.009091,8.8519) (0.00625,8.8373) (0.004167,8.8280) (0.003125,8.8237)};
\node[font=\scriptsize,anchor=south east] at (axis cs:0.033,8.8125) {$141/16$};
\end{axis}
\begin{axis}[at={($(l.east)+(1.6cm,0)$)},anchor=west,width=0.47\textwidth,height=5cm,xmin=0,xmax=0.016,ymin=-5.4,ymax=-3.0,
  xlabel={$\hbar$},ylabel={$Q$},tick label style={font=\scriptsize},label style={font=\small},
  scaled x ticks=false,xtick={0,0.005,0.01,0.015},xticklabel style={/pgf/number format/fixed,/pgf/number format/precision=3},title={(b)},title style={font=\small}]
\addplot[gray,dashed,domain=0:0.016] {-1671/512};
\addplot[only marks,mark=*,mark size=1.6pt,red] coordinates {(0.014286,-5.10252) (0.009091,-4.32907) (0.00625,-3.96281) (0.004167,-3.71491) (0.003125,-3.59683)};
\addplot[red,thin,domain=0:0.0045] {-1671/512-834711/8192*x};
\node[font=\scriptsize,anchor=north east] at (axis cs:0.0155,-3.27) {$-1671/512$};
\end{axis}
\end{tikzpicture}
\caption{Convergence of the relative corrections to the splitting of the lowest outer doublet of
(\ref{triple}) towards the predictions (\ref{gapseries}) (dashed lines). (a) The first coefficient from grid
diagonalization (squares, table \ref{tab:grid}) and from shooting (circles, table \ref{tab:shoot}).
(b) The residual $Q$ of the second coefficient from shooting, with the tangent predicted by the cubic term of the relative splitting.}
\label{fig:conv}
\end{figure}
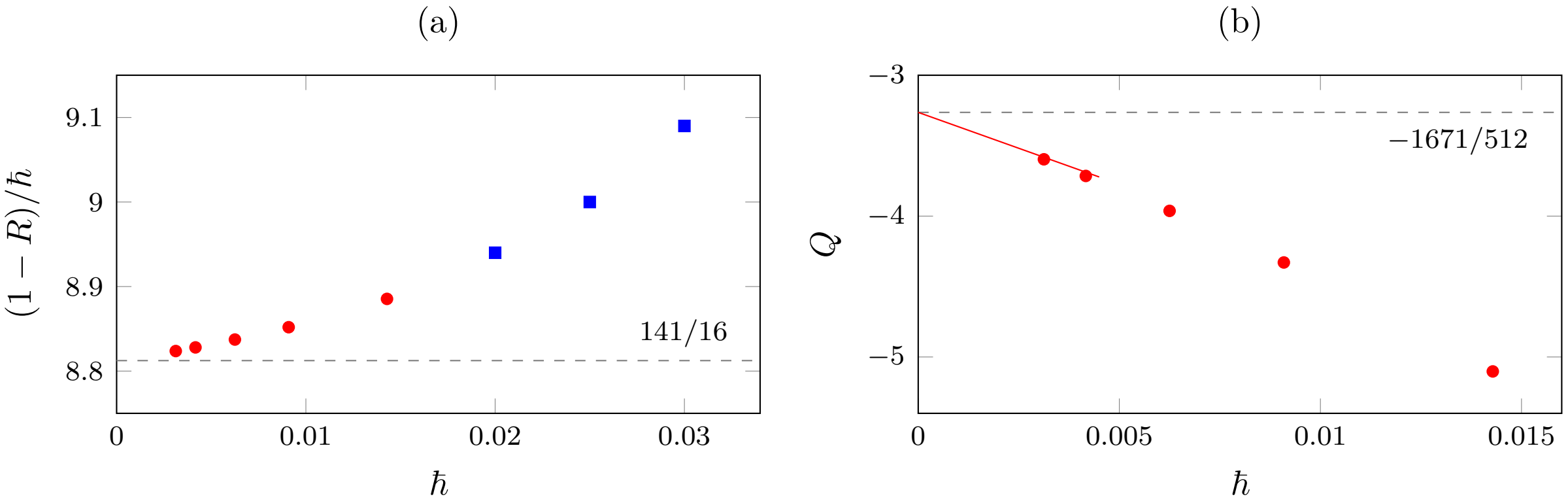

Second, in order to resolve the quadratic term, we define $Q:=(R-1+\frac{141}{16}\hbar)/\hbar^2$ and compute
the splitting by shooting on the half-line, which avoids subtracting two eigenvalues at machine
precision. At $x=0$ we impose
Neumann and Dirichlet conditions for even and odd parity, respectively.
For each parity we match the solution to one vanishing at the outer boundary by
setting their Wronskian to zero at $x=0.8$. The two roots near $E/\hbar=1$ give the splitting
$E_{\rm even}-E_{\rm odd}$. The results are given in table \ref{tab:shoot}.
\begin{table}[htb]
\centering
\begin{tabular}{rcc}
$1/\hbar$ & $\Delta E$ & $Q$ \\ \hline
70 & $2.0787592\times10^{-14}$ & $-5.10252$ \\
110 & $5.6569211\times10^{-23}$ & $-4.32907$ \\
160 & $9.7351185\times10^{-34}$ & $-3.96281$ \\
240 & $5.1642454\times10^{-51}$ & $-3.71491$ \\
320 & $2.5575811\times10^{-68}$ & $-3.59683$ \\
\end{tabular}
\caption{Splitting of the lowest outer doublet of (\ref{triple}) from parity-resolved shooting, and the
residual $Q$ of the second relative correction.}
\label{tab:shoot}
\end{table}
Each entry of table \ref{tab:shoot} is stable at the digits shown when the boundary moves from
$1.60$ to $1.65$ and both the working precision and local Taylor order
increase by twenty. At $1/\hbar=70$ and $110$ the splittings also agree with \cite[table~I]{ST2} to
its printed precision. The residual $Q$ approaches the predicted value $-1671/512\simeq-3.264$, and a
linear extrapolation in $\hbar$ from the last two rows gives $Q(0)\simeq-3.243$. The slope can also be predicted. At $n=0$, expanding (\ref{split}) with
$A^{(3)}=6753/32$ and using (\ref{ellred}) for the energy derivative, one finds
\[
 Q=-\frac{1671}{512}-\frac{834711}{8192}\hbar+O(\hbar^2).
\]
At $1/\hbar=160$, $240$ and $320$ the corresponding slopes $(Q+1671/512)/\hbar$ are $-111.86$, $-108.30$
and $-106.61$, which approach the predicted value $-101.89$.
Both numerical procedures are included in the source package, and the convergence is shown in
figure \ref{fig:conv}.

For the first two excited outer doublets (\ref{A12}) gives $A^{(1)}=\frac{669}{16}$ and $\frac{1821}{16}$, and
$A^{(2)}=\frac{12573}{32}$ and $\frac{54555}{32}$, respectively. Since these coefficients grow quickly with $n$, the
range of $\hbar$ in which the first two terms can be isolated numerically is smaller.

Let us note that the potential (\ref{triple}) is symmetric. For symmetric sextic potentials the WKB
differentials descend to an elliptic quotient, and the genus-two relations reduce to a genus-one P/NP
relation \cite{KKK}. In our normalization it reads
\begin{equation}\label{ellred}
\hbar\frac{\partial}{\partial\hbar}\Big(A+3B\log\hbar\Big)\bigg|_B=-\frac{1}{4\hbar}\,\frac{\partial(E/\hbar)}{\partial B},
\end{equation}
where $A$ is the function in (\ref{split}). We checked that (\ref{ellred}), together with the perturbative
energy of the outer well, reproduces the coefficients (\ref{A12}) for all $n$. Therefore the triple-well
test confirms the ensemble relations on the symmetric slice, where they reduce to genus one. A test of the genuinely genus-two content requires an asymmetric
triple well, in which the two levels can be chosen independently.

The relation (\ref{weighted}) can be written as a flow relation for a residue-preserving
vector field. Together with the generalized Krefl relation for $t_2$, it reproduces the genus-two flow
relation of Koz\c{c}az \cite{Koz} derived in \cite{KKK}, including its normalization. It differs from the
higher-genus P/NP
relation of T\"ure and \"Unsal \cite{TU} in the choice of the periods kept fixed. The details are given in
appendix \ref{app:compare}.

\subsection{Logarithmic potentials}\label{sec:log}
Finally, we consider potentials with logarithmic terms, which appear in the $\beta$-ensemble
realizations of gauge theories with matter \cite{DV}. The simplest example is the Penner-type potential
$W(x)=x-\alpha\log x$, i.e.\ the Laguerre $\beta$-ensemble. In this case one can use the Laguerre version
of the Selberg integral
\begin{equation}
\int_{[0,\infty)^N}\prod_i d\lambda_i\,\lambda_i^{a}e^{-\lambda_i}\,|\Delta(\lambda)|^{2\beta}
=\prod_{j=0}^{N-1}\frac{\Gamma(1+(j+1)\beta)\,\Gamma(a+1+j\beta)}{\Gamma(1+\beta)} ,
\end{equation}
where $a=\alpha\beta/g_s=\alpha/\hbar$. In the quantum mechanics limit one obtains
\begin{equation}
\frac{\partial F_Q}{\partial N}=\Big(1+2N+\frac\alpha\hbar\Big)\log\hbar+\log\Gamma(1+N)
+\log\Gamma\Big(1+N+\frac\alpha\hbar\Big) .
\end{equation}
Now the rescaling of the eigenvalues requires rescaling the coefficient $\alpha$ together with $g_s$, and
the relevant operator is $\hbar\partial_\hbar+\alpha\partial_\alpha$. Acting on the expression above, it
gives $1+2N+\alpha/\hbar$. In other words, the residue $\alpha$ of $W'$ scales like $\hbar$, and the scaled
residue $\alpha/\hbar$ enters the inhomogeneous term.\footnote{The corresponding Schr\"odinger problem is of
Coulomb type and has no instantons, so this example only illustrates the scaling. An example with
instantons is given at the end of this subsection.}

The same holds in general. For $W(x)=\sum_a\alpha_a\log(x-z_a)$ the partition function
depends on $g_s$ and $\alpha_a$ only through the ratios $\alpha_a/g_s$. Therefore
$\big(\hbar\partial_\hbar+\sum_a\alpha_a\partial_{\alpha_a}\big)F_Q=0$, i.e.\ the residues $\alpha_a$ scale like
$\hbar$. The rescaling of the eigenvalues acts only on the positions $z_a$. In the conformal case, relevant
for $SU(2)$ gauge theory with four flavours \cite{DV}, the cross-ratio $q$ of the positions is invariant
under this rescaling. Therefore a P/NP relation along $q$ cannot follow from the scaling alone, and the
$\hbar$-derivative is traded for derivatives with respect to the residues.

This is consistent with the generalized P/NP relation of \c{C}avu\c{s}o\u{g}lu, Koz\c{c}az and
Tezgin \cite{CKT2}. Their relation involves derivatives at
fixed scaled residue $R/g$, i.e.\ along the direction in which the residue is rescaled together with the
coupling, and its equivalent form contains the term $R\,\partial A/\partial R$. Krefl's model provides an
example of this phenomenon with instantons. See also the work of Misumi and Pazarba\c{s}\i{} \cite{MP} on
the residue of the tilted double well. In section \ref{sec:qcdw} the residue is
proportional to $\hbar$, the scaled residue $j$ is kept fixed, and the relation (\ref{noB}) contains only
the $\hbar$-derivative at fixed $j$. It would be interesting to make this correspondence precise for
the Lam\'e and Jacobi elliptic potentials considered in \cite{CKT2} as well.

\paragraph{Resonant tilted double well.} This can be tested in the presence of instantons. For Krefl's model
the function $f$ in the spectral curve is linear, and at infinity the momentum behaves as
$y\simeq W'(x)-\hbar j/x$. The quantum curve therefore contains the logarithmic term $\hbar j\log x$
in the effective superpotential, with a residue proportional to $\hbar$. In terms of the physical coupling
$g=-\hbar$ of section \ref{sec:qcdw} the Schr\"odinger equation at $\delta=1$ reads
\begin{equation}\label{tilted}
-\frac{g^2}{2}\Psi''(x)+\Big(\frac12\Big(x^2-\frac14\Big)^2+g\,j\,x\Big)\Psi(x)=\mathcal E\,\Psi(x),\qquad
\mathcal E=\frac g2\,E_p\big|_{\hbar=-g,\,\delta=1}.
\end{equation}
For integer $j$ the level $n_R$ of the right well and the level $n_L=n_R+j$ of the left well are degenerate
in perturbation theory, with $B=n_L+n_R+1$, and they are split by tunneling, see
figure \ref{fig:wells}(b). The splitting follows from
the exact quantization condition for a double well with asymmetric wells conjectured by Zinn-Justin and
Jentschura \cite{ZJJ1}, which in our conventions reads
\begin{equation}\label{ZJJasym}
\frac{1}{\Gamma\big(\frac12-B_L\big)\,\Gamma\big(\frac12-B_R\big)}=-\frac{1}{2\pi}\Big(\!-\frac2g\Big)^{B_L+B_R}e^{-A},
\end{equation}
where $B_{L,R}(\mathcal E)$ are the perturbative functions of the two wells, $B_L+B_R=B$ and $B_L-B_R=j$.
Near the resonance both Gamma functions have poles, $1/\Gamma(\frac12-B_a)\simeq(-1)^{n_a+1}n_a!\,(B_a-n_a-\frac12)$,
and $\partial_{\mathcal E}B_L=\partial_{\mathcal E}B_R=\frac12\partial_{\mathcal E}B$ at fixed $j$. Solving
(\ref{ZJJasym}) at leading order in $e^{-A/2}$, one finds
\begin{equation}\label{tiltsplit}
\frac{\Delta\mathcal E}{g}=\sqrt{\frac8\pi}\,\frac{1}{\sqrt{n_L!\,n_R!}}\Big(\frac2g\Big)^{B/2}
\frac{\partial(\mathcal E/g)}{\partial B}\,e^{-A/2},\qquad
A=\frac1{3g}-a_1g+a_2g^2-a_3g^3+a_4g^4+\dots,
\end{equation}
where $A$ is the non-perturbative function of section 2 at $\delta=1$ and $\hbar=-g$, with the coefficients
$a_k(B,j)$ given in appendix \ref{app:A}. For $j=0$ this is the familiar formula for the symmetric double
well \cite{ZJJ1,ZJJ2}. Note that the Gamma functions in (\ref{ZJJasym}) are the ones which appear in the
function $a(N)$ of (\ref{a}), i.e.\ they come from the Gaussian normalizations of the two groups of
eigenvalues. We checked (\ref{tiltsplit}) numerically for $j=0,1,2$ and $n_R=0$.\footnote{For
$j=1$ at $g=0.01$ the ratio of the computed splitting to (\ref{tiltsplit}) is $0.906$ if only the leading
term of $A$ is kept, $0.991$ with $a_1$, and $0.99984$ with $a_1,\dots,a_4$. For $j=2$ at $g=0.0075$ the
last ratio is $0.99982$. The splittings were obtained from the power series solution around $x=0$ with
$\Psi(\pm\frac32)=0$.} Since the coefficients
$a_k$ depend on $j$, e.g.\ $a_1=-\frac{17}{4}B^2+\frac34j^2-\frac{19}{12}$,
this tests the P/NP relation (\ref{DU}) for a curve whose residue scales together with $\hbar$. Note also
that the splitting is proportional to the square root of the factor $X=(2/g)^Be^{-A}$, which appears in
the one-instanton sector of the ensemble, see appendix \ref{app:inst}.

\section{Concluding remarks}

In this paper, we studied Krefl's relation between the perturbative energy and the non-perturbative
function of the exact quantization condition. The rescaling of the eigenvalues leaves the quantum
B-period of the cubic ensemble invariant, and the Gaussian normalization of the ensemble gives the
$B$-term which converts Krefl's derivative with respect to $\delta$ into the $\hbar$-derivative of the P/NP
relation. Krefl's model coincides with the quantum-corrected double well of \cite{Koz} and with the
deformed anharmonic oscillator of \cite{CKT1,CKT2}, and the scaled residue is fixed by the total
filling, up to the choice of branch.

For the quartic ensemble the same argument relates the two moduli to derivatives of a single free energy,
and the resulting relations coincide with those obtained independently from the Whitham construction
\cite{KKK}.
For the symmetric triple well the leading splitting is fixed by the parity-resolved analysis of
\cite{ST2}, while the energy derivative and the ensemble barrier period predict the first two relative
corrections (\ref{gapseries}). We extracted them from the numerically computed splitting without fitting
its normalization. For the symmetric triple well these coefficients also follow from the genus-one relation on the elliptic
quotient \cite{KKK}.

There are several potential directions to extend our work.

It would be interesting to derive the fluctuation series (\ref{A12}) from a parity-resolved exact-WKB
analysis \cite{SKMU,BK} or from the spectral path integral \cite{TU2}, which would connect the ensemble
period directly to the leading splitting of \cite{ST2}. An asymmetric triple well would test the genuinely genus-two content of the relations, since
the symmetric one reduces to genus one \cite{KKK}.

It would be interesting to understand how fixing both perturbative periods in (\ref{weighted}), as in
\cite{KKK}, is related to the higher-genus P/NP relations of \cite{TU,G2}, where only one perturbative
period is kept fixed. In \cite{CT} it was asked whether the higher-genus relations can be written as
identities for the Nekrasov-Shatashvili prepotential, in the spirit of Matone's relation. For the
ensembles considered here, the relations take such a form, since the moduli are derivatives of a single
free energy.
It would be interesting to extend this to general higher-genus potentials.

For polynomial potentials the residue-preserving flows of \cite{Koz} correspond in the
ensemble to the rescaling of $\hbar$ and to the flows of the couplings at fixed total filling. It would be interesting to extend this dictionary to the elliptic potentials of
\cite{CKT2,Koz}, using the $\beta$-ensembles with logarithmic potentials.

Finally, it would be interesting to derive the correspondence between quantum mechanical instantons and
eigenvalue tunneling directly from the ensemble. A natural question is whether the exact quantization
conditions of multi-well potentials can be obtained from the Nekrasov-Shatashvili quantization condition
of the ensemble, as happens for the cubic potential \cite{Krefl1}.

\acknowledgments

I would like to thank Kemal Tezgin and Can Koz\c{c}az for discussions.
All numerical computations in this paper were carried out with Claude (Anthropic) and ChatGPT (OpenAI).
Parts of the symbolic computations, of the code and of the drafting of this paper were also carried out
with the assistance of these AI systems. This work is supported in part by the Istanbul
Integrability and Stringy Topics Initiative (istringy.org) and by access granted to AI models through
Anthropic's Claude Team plan for scientists and OpenAI's ChatGPT for Academic Researchers program. 

\appendix
\section{Large $N$ limit and Matone's relation}\label{app:largeN}
In the large $N$ limit of \cite{Krefl1} one sets $N=S/\hbar$ at fixed $S$,
and $\F$ becomes the free energy $F_{NS}$ of the refined topological string in the Nekrasov-Shatashvili
limit \cite{NS,ACDKV,DV}. Since $\hbar\partial_\hbar|_N=\hbar\partial_\hbar|_S+S\partial_S$, the identity
(\ref{Euler}) becomes the homogeneity of $F_{NS}$,
\begin{equation}
\Big(\hbar\partial_\hbar+S\partial_S+\tfrac23\delta\partial_\delta\Big)F_{NS}=\kappa,
\end{equation}
with weights $[\hbar]=[S]=1$ and $[\delta]=\tfrac23$.\footnote{The shift
$S\to S+\frac{1+j}{2}\hbar$ used in \cite{Krefl1} preserves these weights.} Writing after this shift
$F_{NS}=\sum_g\hbar^{2g-2}F_g(S,\delta)$, each $F_g$ has weight $2-2g$ up to logarithmic terms. At genus
zero the relation (\ref{hMatone}) gives
\begin{equation}
E^{(0)}=\frac{6}{\delta}\Big(S\frac{\partial F_0}{\partial S}-2F_0\Big),\qquad E_p=\frac{E^{(0)}}{\hbar}+O(\hbar^0),
\end{equation}
which is Matone's relation $u\propto 2\mathcal F-a\,\partial_a\mathcal F$ \cite{Matone} for the cubic
Dijkgraaf-Vafa geometry.\footnote{As a check, $F_0\supset-\frac13S\delta^{3/2}$ gives
$E^{(0)}=2S\sqrt\delta$, i.e.\ $E_p\simeq B\sqrt\delta$.} Thus the P/NP relation and Krefl's relation are the finite-$N$ versions of the special geometry
relations of the Nekrasov-Shatashvili limit.

\section{Further genus-one examples}\label{app:genus1}
\subsection{Cubic oscillator}\label{app:cubic}
The steps of section \ref{sec:quartic} also apply to the cubic oscillator
$H=-\frac{\hbar^2}{2}\partial_q^2+\frac{\omega^2}{2}q^2+G\,q^3$. In the conventions of \cite{JSZJ}, where the
cubic coupling is $\sqrt g$, one has $\varepsilon=\omega\,E_3(B,g)$ with $g=G^2\hbar\,\omega^{-5}$. Define $A:=A_3(B,g)+B\log(g/\hbar)$. The deformation parameter is fixed by requiring that the coefficient
of the resulting relation does not depend on $\omega$, which gives $t=\omega^4$. Then the P/NP relation
$\partial_BE_3=-\frac{15}{2}g(B+g\partial_gA_3)$ \cite{AC,GT} leads to
\begin{equation}\label{Kreflcubic}
\frac1\hbar\frac{\partial\varepsilon}{\partial N}=6G^2\,\frac{\partial A}{\partial t},\qquad t=\omega^4 .
\end{equation}
We checked (\ref{Kreflcubic}) through $O(\hbar^5)$ with the expansions of \cite{GT}.

\subsection{Quadratic quantum correction}\label{app:quad}
The argument of section \ref{sec:ckt} also applies to the second example of \cite{Koz}, namely the double
well with a quadratic quantum correction, $U(z;g)=\frac12z^2(z-1)^2+g\,c\,z^2$. With $a=1+2cg$ and
$z=\sqrt a\,q$ one finds $U=a^2V(q;\eta)$, where
\begin{equation}
\eta=a^{-1/2},\qquad g_e=g\,a^{-3/2},\qquad E_{\rm K}(B_{\rm K},g,c)=\sqrt a\,E_{\rm CKT}(B_{\rm K},g_e,\eta),
\qquad c=\frac{R(\eta)}{g_e} .
\end{equation}
The frequency is $\omega=\sqrt a$, and $c$ is again the scaled residue. In this case
$g\partial_g|_c=\frac12\big((3\eta^2-1)g_e\partial_{g_e}+\eta(\eta^2-1)\partial_\eta\big)$, and the relation
for the deformed anharmonic oscillator gives
\begin{equation}
\frac{\partial E_{\rm K}}{\partial B_{\rm K}}=-\frac{3g^2}{1+2cg}\,\frac{\partial\mathcal A}{\partial g}\bigg|_{B_{\rm K},c},
\end{equation}
which is the modified relation of \cite{Koz}. The factor
$1+2cg=\omega^2$ is the Jacobian of the rescaling, like the powers of the frequency in
section \ref{sec:quartic} and appendix \ref{app:cubic}.\footnote{We checked the map of the energies through $O(g^4)$. We also checked that
the expansions given in \cite{Koz} satisfy this relation through $O(g^3)$ in the instanton function.}

\section{Mathieu equation and $SU(2)$ gauge theory}\label{app:mathieu}
In \cite{Krefl2} Krefl applied the same ideas to the Nekrasov-Shatashvili limit of pure $SU(2)$ gauge
theory.\footnote{This theory can also be realized as a $\beta$-ensemble via the AGT correspondence, see
\cite{DV} and references therein.} The corresponding quantum mechanical problem is the Mathieu equation,
which can be written in the form of the critical Sine-Gordon model \cite{Krefl2}
\begin{equation}
-\frac{\hbar^2}{2}\Psi''(x)+\frac{\Lambda^2}{16}\big(1-\cos4x\big)\Psi(x)=\hbar\Lambda\,E\,\Psi(x) ,
\end{equation}
where $\Lambda$ stands for the dynamical scale, and $E_p$ denotes the perturbative part of $E$. In this
case the exact quantization condition contains
$B=N+\frac12$ and the function $A(N)=\frac\Lambda\hbar-2B\log\Lambda+O(\hbar)$. Krefl observed \cite{Krefl2}
that
\begin{equation}\label{KreflSG}
\frac{\partial E_p}{\partial N}=\hbar\,\frac{\partial A}{\partial\Lambda} ,
\end{equation}
which is the analogue of (\ref{Krefl}), with $\Lambda$ playing the role of $\delta$.

Since the coordinate $x$ is periodic, one cannot rescale it. However, after dividing the equation by
$\Lambda^2$ one sees that $E$ depends on $\hbar$ and $\Lambda$ only through $\hbar/\Lambda$. Therefore the
analogue of the scaling identity takes the form
\begin{equation}\label{AidentitySG}
\hbar\frac{\partial A}{\partial\hbar}+\Lambda\frac{\partial A}{\partial\Lambda}=-2B .
\end{equation}
The factor of two comes from the two Gaussian factors $\Gamma(\frac12\pm B)$ in the quantization condition
\cite{Krefl2}, in agreement with section \ref{sec:gauss}. Inserting (\ref{AidentitySG}) into (\ref{KreflSG})
one finds
\begin{equation}
\frac{\partial E_p}{\partial B}=-\frac{\hbar}{\Lambda}\Big(2B+\hbar\frac{\partial A}{\partial\hbar}\Big),
\end{equation}
which for $g=\hbar/\Lambda$ is the P/NP relation for the Sine-Gordon potential obtained by Dunne
and \"Unsal, $\partial_BE=-2Bg-g^2\partial_gA$ \cite{DU1}. Krefl's relation (\ref{KreflSG}) and the P/NP
relation are also equivalent in this case. We checked this with the perturbative energy of
\cite{Krefl2}, which we recomputed by the hypervirial method through $O(\hbar^5)$, and with the function
$A$ of \cite{ZJJ1,ZJJ2}, as given in \cite{Krefl2}, through $O(\hbar^4)$.

In gauge theory language the identity (\ref{AidentitySG}) is the homogeneity of the Nekrasov-Shatashvili
prepotential in $a$, $\hbar$ and $\Lambda$. Together with the quantum Matone relation
$u=c_t\Lambda\,\partial F/\partial\Lambda+c_A\hbar^2$ used in \cite{Krefl2}, it leads to an
$\hbar$-derivative form of the Matone relation, in the spirit of \cite{BDU} and of (\ref{hMatone}).
This example also fits the uniform form (\ref{flow}). For $\varepsilon=\Lambda E$,
$\omega=\Lambda$, $t=\Lambda$ and $A_{-1}=\Lambda/\hbar$ the relation (\ref{flow}) is
(\ref{KreflSG}) multiplied by $\Lambda$, i.e.\ the deformation parameter is the frequency itself.

\section{Comparison with other genus-two relations}\label{app:compare}
Here we compare the relations of section \ref{sec:genus2} with other approaches. We start with the
higher-genus flow relation proposed by Koz\c{c}az \cite{Koz}. For the sextic potential
$V(z)=z^6+a_4z^4+a_3z^3+a_2z^2+a_1z+a_0$ it reads
\begin{equation}\label{Koz37}
\widehat{\mathcal V}\mathcal A_i=\frac{1}{8g^2}\Big((a_4-2)\frac{\partial a_0}{\partial b_i}
+3a_3\frac{\partial a_1}{\partial b_i}\Big),\qquad i=1,2 .
\end{equation}
In \cite{Koz} the vector field $\widehat{\mathcal V}$ is not specified for the sextic potential, and the
relation was derived in \cite{KKK} from the Whitham construction. This derivation relies on the quantum
Riemann bilinear identity. For
polynomial spectral curves with simple turning points the turning-point contributions to its quantum
corrections cancel at least through $O(\hbar^8)$, while a residue at infinity, as for the sextic
potential, gives an additional contribution \cite{G2}. This is the polynomial
analogue of the cancellation conjectured in \cite{Koz} for elliptic potentials. For meromorphic
potentials the cancellation was shown to all orders in \cite{CT}, see also \cite{KKK}. Here we show that (\ref{Koz37}), including its
normalization, also follows from the ensemble relations of section \ref{sec:genus2}, without using the
bilinear identity, and we identify the corresponding vector field.

Write the potential of (\ref{QMg2}) in the form of \cite{Koz}, $V(z)=W'(z)^2-\hbar f_1(z)$. Since
$W'(z)^2=z^6+4t_2z^4+2t_1z^3+4t_2^2z^2+4t_1t_2z+t_1^2$, one has
\begin{equation}
a_4=4t_2,\qquad a_3=2t_1,\qquad a_2=4t_2^2-\hbar\kappa,\qquad a_1=4t_1t_2-\hbar c_1,\qquad a_0=t_1^2-\hbar c_0 .
\end{equation}
The residue of the momentum at infinity is proportional to $a_2-\frac14a_4^2=-\hbar\kappa$, i.e.\ to $\hbar$
times the total filling, as in section \ref{sec:qcdw}. The perturbative periods are
$b_a=\frac12m_a$, and the derivative with respect to $b_a$ at fixed $\kappa$ is
$2(\partial_{m_a}-\partial_{m_3})=\partial_{N_a}$. The other independent filling is held fixed in this derivative. The logarithmic coefficient
in (\ref{weighted}) is $\ell_i=b_3-b_i$. Indeed, under the quartic dilation the distance and curvature
logarithms in (\ref{Aa}) each contribute $(m_i-m_3)/4$, while the full period has weight zero. For the
barrier between the middle and an outer well on the symmetric slice this gives $\ell_2=3B$, as in
(\ref{ellred}). At fixed couplings one has
$\partial_{b_i}a_1=-\hbar\,\partial_{N_i}c_1$ and $\partial_{b_i}a_0=-\hbar\,\partial_{N_i}c_0$, where
$c_1=\hbar\,\partial_{t_1}\F$ and $c_0=\hbar\,\partial_{t_2}\F$ play the role of the moduli $u_1$ and $u_2$.
Then the weighted relation (\ref{weighted}) with $w_1=\frac34$ and $w_2=\frac12$ can be written as
\begin{equation}
\hbar\frac{\partial\Pi^B_i}{\partial\hbar}=\ell_i+\hbar\frac{\partial A_i}{\partial\hbar}
=\frac{1}{8\hbar^2}\Big(a_4\frac{\partial a_0}{\partial b_i}+3a_3\frac{\partial a_1}{\partial b_i}\Big),
\end{equation}
where the derivative is taken at fixed $t_k$, $\kappa$ and $b_i$. The flow $\hbar\partial_\hbar$ at fixed couplings preserves the
scaled residue $\kappa$. The vector field $\partial_{t_2}$ also preserves the residue, and
by the first relation of the list in section \ref{sec:genus2} one has
$\partial_{t_2}\Pi^B_i=\hbar^{-1}\partial_{N_i}c_0=-\hbar^{-2}\partial_{b_i}a_0$. Hence for the vector field
\begin{equation}\label{V0}
\widehat{\mathcal V}=\hbar\,\partial_\hbar+\frac14\,\partial_{t_2},
\end{equation}
lifted to fixed $b_i$, one finds
\begin{equation}
\widehat{\mathcal V}\,\Pi^B_i=\frac{1}{8\hbar^2}\Big((a_4-2)\frac{\partial a_0}{\partial b_i}
+3a_3\frac{\partial a_1}{\partial b_i}\Big),\qquad i=1,2 .
\end{equation}
This is (\ref{Koz37}) with $g=\hbar$ and with the dual quantum periods $\mathcal A_i$ identified with
$\Pi^B_i$, as in the genus-one case of section \ref{sec:qcdw}. The shift $a_4\to a_4-2$ comes from
the $\partial_{t_2}$ component of the vector field, i.e.\ from the generalized Krefl relation for $t_2$. 

In the variables of \cite{Koz} the vector field (\ref{V0}) acts on $(g,a_4,a_3,a_2)$ as
$g\partial_g+\partial_{a_4}+\big(a_2-\frac14a_4^2+\frac12a_4\big)\partial_{a_2}$. The rescaling of $z$ is
generated by $\mathcal S=g\partial_g+\frac14\sum_k(6-k)a_k\partial_{a_k}$, which annihilates all quantum periods. Subtracting it, one finds
$\widehat{\mathcal V}-\mathcal S=-\frac14\widetilde{\mathcal V}$ with
\begin{equation}\label{Vtilde}
\widetilde{\mathcal V}=2(a_4-2)\,\partial_{a_4}+3a_3\,\partial_{a_3}+a_4(a_4-2)\,\partial_{a_2},
\end{equation}
lifted to fixed $b_i$. This vector field acts at fixed $g$ and preserves the residue,
$\widetilde{\mathcal V}\big(a_2-\frac14a_4^2\big)=0$, and the flow relation becomes
\begin{equation}
\widetilde{\mathcal V}\,\Pi^B_i=-\frac{1}{2g^2}\Big((a_4-2)\frac{\partial a_0}{\partial b_i}
+3a_3\frac{\partial a_1}{\partial b_i}\Big).
\end{equation}
Thus the weights $(a_4-2)$ and $3a_3$ of (\ref{Koz37}) are, up to a factor of two in the first
one, the components of the residue-preserving vector field along $a_4$ and $a_3$. 

In \cite{KKK} the relation (\ref{Koz37}) is obtained for the flow $g\partial_g+\partial_{a_4}$ on the
parameters $(g,a_4,a_3)$, lifted to fixed residue and fixed $b_i$. Since $\frac14\partial_{t_2}=\partial_{a_4}+\dots$,
this is the vector field (\ref{V0}).

T\"ure and \"Unsal obtained a P/NP relation for anharmonic oscillators of arbitrary genus \cite{TU}. In
their setting there is one perturbative well, and the relation contains
the periods of the remaining cycles, which are not fixed by the quantization. In our setting all the
perturbative periods are kept fixed, as in the ensemble, and one deals with a multi-parameter spectral
problem. With a single coupling (\ref{weighted}) reduces to the P/NP relation in its simplest form, so it does
not by itself describe the quintic and sextic oscillators of \cite{GT}. For these oscillators the
scaling argument with one fixed perturbative period leads to a relation whose coefficient is an
energy-dependent pairing of the quantum well and barrier periods \cite{G2}. In the examples considered
there, it is equivalent to the relation of \cite{TU}.

\section{Remarks on instanton sectors}\label{app:inst}

The remarks of this appendix rely on the trans-series form of the free energy proposed in
\cite{Krefl1}, which we do not derive.

We assume that (\ref{Euler}) extends to the full free energy, i.e.\ that the continued contours and the
Stokes data of the non-perturbative completion are preserved by the rescaling of section \ref{sec:scaling}. The instanton parameter of \cite{Krefl1}, which in our conventions reads
$\Lambda(\delta)=e^{\delta^{3/2}/(3\hbar)}=e^{-\delta^{3/2}/(3g)}$ with $g=-\hbar$, is scale invariant.\footnote{It should not be confused with the dynamical scale of appendix
\ref{app:mathieu}.} Hence each sector $\F^{(n)}\propto\Lambda^n$ of the trans-series satisfies $\Eu\,\F^{(n)}=0$ for
$n\ge1$. The Matone-type relation was proposed in \cite{Krefl1} to hold sector by sector, and in
\cite{Krefl2} it was derived for the ensemble without a perturbative expansion. Then one has
$E^{(n)}=\frac{6\hbar}{\delta}\,\hbar\,\partial_\hbar\F^{(n)}$, and $\F^{(n)}$ is fixed by $E^{(n)}$ without an
integration constant.

For the one-instanton sector one can write Krefl's result as $E^{(1)}=c(N)\,X\,\partial_NE_p$, where
$X=(-2/\hbar)^{B}e^{-A}=(2/g)^Be^{-A}$ and $c(N)=i/\big(2\,(N+s^+)!\,(N-s^--1)!\big)$. By (\ref{Aidentity}) one has
$\Eu X=0$, and one obtains
\begin{equation}\label{F1}
\F^{(1)}=-c(N)\Big(\!-\frac2\hbar\Big)^{B}e^{-A}\ \propto\ e^{-\partial_N\F^{(0)}} .
\end{equation}
Thus the scaling identity fixes the prefactor to be $(-2/\hbar)^B$, without an additional power of
$\hbar$.\footnote{Compare with \cite{Krefl1}, where it is written only up to
normalization.} In the conventions of section 2 the physical
coupling is $g=-\hbar$, see section \ref{sec:qcdw}. Then $A=\delta^{3/2}/(3g)-\frac32B\log\delta+O(g)$, and $X$ is exponentially
small for $g>0$. The two forms of the instanton factor used in \cite{Krefl1},
$e^{-A}$ and $e^{-A_p}\Lambda$, coincide once $\Lambda$ is written in terms of $g$ as above.
This convention is confirmed by the tilted double well of section \ref{sec:log}, where the numerically
computed splitting is proportional to $X^{1/2}$ with the same function $A$, see (\ref{tiltsplit}). The function
$\F^{(1)}$ has the form familiar from eigenvalue tunneling in matrix models \cite{MSW}. This supports the
expectation of \cite{Krefl1} that quantum mechanical instantons correspond to eigenvalue tunneling in the ensemble. The
results of section \ref{sec:genus2}, where the non-perturbative functions describe the transfer of one eigenvalue
between two wells, point in the same direction. We do not know how to derive this
correspondence.

The same statements can be tested for the Sine-Gordon model of appendix \ref{app:mathieu}, where Krefl computed the one-
and two-instanton free energies \cite{Krefl2}. They are given by
$F^{(1)}_{np}\,\xi\propto e^{-\Pi^+}$ and
$F^{(2)}_{np}\,\xi^2=\big(1+\frac{\cos^2\theta}{\pi}\partial_N\big)e^{-2\Pi^+}$, up to integration constants
$c^{(n)}$, where $\Pi^+=\log\Gamma(\frac12+B)-B\log(-\frac2\hbar)+\frac12A$ and $\theta$ is the Bloch angle.
Using (\ref{AidentitySG}) one finds
$\big(\hbar\partial_\hbar+\Lambda\partial_\Lambda\big)\Pi^+=B-B=0$. Hence both instanton sectors are scale
invariant. The integration constants $c^{(n)}$,
which are left undetermined in \cite{Krefl2}, must vanish, since a $\Lambda$-independent function cannot be
proportional to $\xi^n=e^{-n\Lambda/(2\hbar)}$.

\section{Expansions for the quartic oscillator}\label{app:exp}
Here we collect the expansions used in section \ref{sec:quartic}. The perturbative energy of
$H_4=-\frac12\partial_q^2+\frac12q^2+gq^4$ was computed by the hypervirial recursion
\begin{equation}
(j+1)\langle q^{j+1}\rangle=2jE\langle q^{j-1}\rangle-(2j+4)g\langle q^{j+3}\rangle
+\tfrac14j(j-1)(j-2)\langle q^{j-3}\rangle,
\end{equation}
together with the Hellmann-Feynman theorem $\partial_gE=\langle q^4\rangle$, symbolically in
$B$.\footnote{The perturbative coefficients for a general level are known to high orders, see \cite{AC0,JSZJ}. We recomputed them as an independent check.} One finds
\begin{align}\nonumber
E_4(B,g)=&\,B+g\Big(\frac38+\frac32B^2\Big)-g^2\Big(\frac{67}{16}B+\frac{17}{4}B^3\Big)
+g^3\Big(\frac{1539}{256}+\frac{1707}{32}B^2+\frac{375}{16}B^4\Big)\\ \nonumber
&-g^4\Big(\frac{305141}{1024}B+\frac{89165}{128}B^3+\frac{10689}{64}B^5\Big)\\
&+g^5\Big(\frac{1456569}{2048}+\frac{9317949}{1024}B^2+\frac{587265}{64}B^4+\frac{87549}{64}B^6\Big)+O(g^6).
\end{align}
Through $O(g^4)$ this agrees with \cite{JSZJ,GT}, and at $B=1/2$ it reproduces the known ground-state
coefficients $-\frac{30885}{128}$ and $\frac{916731}{256}$. The non-perturbative function in terms of $B$
reads\footnote{In \cite{GT} the function $A_4$ is given in terms of $E$. Here we substituted
$E=E_4(B,g)$. Our $g^4$ term differs from the one in \cite{GT}, where the
contribution of the $g^4$ term of $A_4(E,g)$ is missing. The expression given here satisfies the P/NP
relation at this order. Corrections to the higher-degree series of \cite{GT} are listed in \cite{G2}.}
\begin{align}\nonumber
A_4(B,g)=&-\frac1{3g}-g\Big(\frac{67}{48}+\frac{17}{4}B^2\Big)+g^2\Big(\frac{569}{32}B+\frac{125}{8}B^3\Big)
-g^3\Big(\frac{305141}{9216}+\frac{89165}{384}B^2+\frac{17815}{192}B^4\Big)\\
&+g^4\Big(\frac{3105983}{2048}B+\frac{195755}{64}B^3+\frac{87549}{128}B^5\Big)+O(g^5).
\end{align}
With these expansions the relation (\ref{Kreflquartic}) holds through $O(\hbar^4)$. Since the P/NP
relation at this order involves the $g^5$ term of $E_4$, which is not given in \cite{GT}, this also
provides a consistency check of the published $A_4(E,g)$ at order $g^4$.

\section{Higher orders of $A$ for Krefl's model}\label{app:A}
For the model of section 2 write
\begin{equation}
E_p=\sqrt\delta\sum_{k\ge0}e_k(B,j)\Big(\frac{\hbar}{\delta^{3/2}}\Big)^k,\qquad
A=-\frac{\delta^{3/2}}{3\hbar}-\frac32B\log\delta+\sum_{k\ge1}a_k(B,j)\Big(\frac{\hbar}{\delta^{3/2}}\Big)^k .
\end{equation}
Then Krefl's relation (\ref{Krefl}) gives $a_k=\frac{1}{3k}\,\partial_Be_{k+1}$. The coefficients $e_k$ follow
from the perturbative energy of $\frac12z^2(z-1)^2+g\alpha z$, computed by the hypervirial method, and the
dictionary of section \ref{sec:qcdw}. One finds
\begin{align}\nonumber
a_1&=-\frac{17}{4}B^2+\frac34j^2-\frac{19}{12},\qquad
a_2=\frac{125}{8}B^3-\frac{43}{8}Bj^2+\frac{153}{8}B,\\ \nonumber
a_3&=-\frac{17815}{192}B^4+\frac{1485}{32}B^2j^2-\frac{23405}{96}B^2-\frac{101}{64}j^4+\frac{821}{32}j^2
-\frac{22709}{576},\\
a_4&=\frac{87549}{128}B^5-\frac{7105}{16}B^3j^2+\frac{50715}{16}B^3+\frac{4775}{128}Bj^4-\frac{47675}{64}Bj^2
+\frac{217663}{128}B .
\end{align}
The coefficients $a_1$ and $a_2$ reproduce the expansion of \cite{Krefl1} given in section 2. At $j=0$,
$B=2B_{\rm K}$ and $\hbar=-g$ the coefficients $a_1$, $a_2$ and $a_3$ reproduce the non-perturbative function
of the symmetric double well given in \cite{DU1}. With $B=1+j+2N$ the terms of the highest degree in $j$
are $-\frac72j^2$, $\frac{41}{4}j^3$, $-\frac{1151}{24}j^4$ and $\frac{8871}{32}j^5$, and that of $a_5$ is
$-\frac{144827}{80}j^6$, in agreement with (\ref{Scl}).

\bibliographystyle{utphys}
\bibliography{refs}
\end{document}